\documentclass[twocolumn,showkeys,showpacs,preprintnumbers,prd,superscriptaddress,nofootinbib]{revtex4-1}
\usepackage{graphicx}
\usepackage{epsf}
\usepackage{bm}
\usepackage{amsmath}
\usepackage{amsfonts}
\usepackage{amssymb}
\usepackage{epstopdf}
\usepackage{natbib}
\usepackage{color}
\usepackage{verbatim}
\usepackage{multirow}
\usepackage{bm}
\usepackage[dvipsnames, usenames]{xcolor}
\definecolor{linkcolor}{rgb}{0.0,0.3,0.5}
\usepackage[unicode, colorlinks=true, linkcolor=linkcolor, citecolor=linkcolor, filecolor=linkcolor,urlcolor=linkcolor, pdfusetitle]{hyperref}\usepackage{listings}
\usepackage{soul}
\usepackage{orcidlink}
\usepackage{enumitem}  
\usepackage[caption=false]{subfig}
\begin{document}

\newcommand{\dg}[1]{\textcolor{red}{[DG: #1]}}

\newcommand{\at}[1]{\textcolor{blue}{\bf [AT: #1]}}
\newcommand{\attext}[1]{\textcolor{blue}{#1}}
\newcommand{\fd}[1]{\textcolor{cyan}{\bf [FD: #1]}}
\newcommand{\rms}[1]{\textcolor{purple}{\bf [RM: #1]}}
\newcommand{\Wmc}{w} 

\definecolor{joncolor}{rgb}{0.85,0.33,0.0}
\newcommand{\jon}[1]{\textcolor{joncolor}{#1}}
\newcommand{\joneq}{\color{joncolor}}

\title{Reconstructing and interpreting waveform deviations in gravitational-wave astronomy }

\author{Rafael M. Santos\,\orcidlink{0009-0000-4352-8874}}
\email{rafael.mancini@inpe.br}
\affiliation{Divis\~ao de Astrof\'isica, Instituto Nacional de Pesquisas Espaciais, Avenida dos Astronautas 1758, S\~ao Jos\'e dos Campos, 12227-010, SP, Brazil}
\author{Francisco Duque\,\orcidlink{0000-0003-0743-6491}}
\affiliation{Gravitation Astroparticle Physics Amsterdam (GRAPPA), University of Amsterdam, Science Park 904, 1098 XH Amsterdam, The Netherlands}
\affiliation{Max Planck Institute for Gravitational Physics (Albert Einstein Institute), Am M\"{u}hlenberg 1, 14476 Potsdam, Germany}

\author{Alexandre Toubiana\,\orcidlink{0000-0002-2685-1538}}
\affiliation{Dipartimento di Fisica ``G. Occhialini'', Universit\`a degli Studi di Milano-Bicocca, Piazza della Scienza 3, 20126 Milano, Italy}
\affiliation{INFN, Sezione di Milano-Bicocca, Piazza della Scienza 3, 20126 Milano, Italy}

\author{Jonathan R. Gair\,\orcidlink{0000-0002-1671-3668}}
\affiliation{Max Planck Institute for Gravitational Physics (Albert Einstein Institute), Am M\"{u}hlenberg 1, 14476 Potsdam, Germany}

\author{Davide Gerosa\,\orcidlink{0000-0002-0933-3579}}
\affiliation{Dipartimento di Fisica ``G. Occhialini'', Universit\`a degli Studi di Milano-Bicocca, Piazza della Scienza 3, 20126 Milano, Italy}
\affiliation{INFN, Sezione di Milano-Bicocca, Piazza della Scienza 3, 20126 Milano, Italy}

\begin{abstract}
Robustly characterizing the properties of compact binaries, testing general relativity, and probing astrophysical environments are key science objectives of gravitational-wave astronomy. Pursuing them requires comparing different waveform models to determine which best describes the data. Each model requires its own analysis, which ties the data characterization to the model used to interpret it. This is a significant limitation when the available models are incomplete or inaccurate, and repeating the analysis for each model is becoming computationally prohibitive as the number of observations grows. In this work, we implement a two-step framework that decouples the characterization of the data from its interpretation. We augment a base waveform with flexible corrections, trading systematic uncertainties for statistical errors, and then remap the reconstructed deviations onto physics-informed models. Using mock LISA observations of massive black-hole binaries, we show that our approach mitigates biases in the inferred source parameters and reconstructs deviations at different post-Newtonian orders, of the type produced by accretion disks, dipolar radiation, and non-Kerr quadrupole moments, including cases where multiple effects coexist at different post-Newtonian orders. In all cases considered, the method is able to identify the correct model and flag inadequate ones through a goodness-of-fit statistic. Our framework can be applied to other source classes and also offers a promising approach to mitigating the propagation of systematic errors between overlapping signals, as expected in LISA and next-generation ground-based detectors.
\end{abstract}



\maketitle

\section{Introduction}
Gravitational waves (GWs) from compact binaries (CBs) carry information about their properties, their astrophysical environments and the dynamics of gravity in the strong-field regime. Deviations from vacuum General Relativity (GR)
can arise from environmental effects%
~\cite{Barausse:2014tra,Kocsis:2011dr} or modifications to the
generation or propagation of GWs%
~\cite{Berti:2015itd,Barack:2018yly,LISA:2022kgy}.
While LIGO-Virgo-KAGRA (LVK) observations have so far yielded no compelling evidence for
such deviations%
~\cite{LIGOScientific:2026qni,LIGOScientific:2026fcf,LIGOScientific:2026wpt},
their detection and interpretation are key science objectives
of next-generation detectors~\cite{Yunes:2025xwp}, such as
Cosmic Explorer (CE)~\cite{Reitze:2019iox,Evans:2021gyd},
the Einstein Telescope (ET)~\cite{ET:2025xjr,Punturo:2010zz},
the Laser Interferometer Space Antenna (LISA)%
~\cite{LISA:2017pwj,LISA:2024hlh},
TianQin~\cite{TianQin:2020hid} and Taiji~\cite{Ruan:2018tsw},
which will observe a larger number of sources at higher
signal-to-noise ratios (SNRs).

Constructing accurate waveform models is challenging even in vacuum
GR~\cite{Purrer:2019jcp,LISAConsortiumWaveformWorkingGroup:2023arg},
and few models beyond vacuum GR include the merger and
ringdown~\cite{Julie:2024fwy,Roy:2025kra}, despite growing efforts
in numerical relativity~\cite{Kovacs:2020pns,Ripley:2022cdh,Corman:2024cdr,
Lara:2026xcs,East:2020hgw,Held:2025ckb}.
A common approach is therefore to model departures from vacuum GR
by adding phenomenological corrections to the waveform during the
inspiral, merger, and ringdown, and to constrain these corrections
one at a time~\cite{Ghosh:2016qgn,Ghosh:2017gfp,Meidam:2017dgf,
Roy:2025gzv,Mehta:2022pcn,Brito:2018rfr,Maggio:2022hre,Pompili:2025cdc}.
For example, degeneracies between deviations in the post-Newtonian
(PN) coefficients~\cite{Arun:2006hn,Arun:2006yw,Yunes:2009ke,Mishra:2010tp,
Li:2011cg,Li:2011vx,Cornish:2011ys,Datta:2022izc,Mahapatra:2025cwk}
typically lead to tests that vary one coefficient at a
time~\cite{LIGOScientific:2026fcf}. This ties the interpretation of
the data to the form of the correction assumed in the analysis.
A test can still detect a deviation with a different frequency
dependence~\cite{Meidam:2017dgf, Garg:2024qxq}, so a detection alone leaves open
whether the chosen correction describes it adequately. 

Assessing waveform systematics or comparing physical models is also
computationally expensive, since each model requires a separate Bayesian
analysis~\cite{Xie:2024ubm}. Repeating the analysis becomes particularly
demanding when signals overlap, as expected for LISA%
~\cite{Cornish:2005qw,Littenberg:2023xpl,Katz:2024oqg,
Strub:2024kbe,Deng:2025wgk}
and, to a lesser extent, for CE and ET%
~\cite{ET:2025xjr,Bavera:2021wmw,Evans:2021gyd,Zhou:2022nmt,
Zhong:2022ylh,Zhong:2024dss,Johnson:2024foj}.
In this setting, overlap complicates the reanalysis of individual
sources~\cite{Duque:2026jop}, and inaccuracies in the waveform for one
source can bias the reconstruction of other signals and of the
instrumental noise%
~\cite{Samajdar:2021egv,Janquart:2022fzz,Relton:2021cax,
Pizzati:2021apa,Himemoto:2021ukb,Dang:2023xkj,Agrawal:2026ohy}.

We propose to address these challenges by decoupling the
reconstruction of waveform deviations from their interpretation.
The data are then characterized only once, with minimal assumptions
on the form of the deviation, and future models can be tested against
the same reconstruction. The same idea of separating characterization
and interpretation was proposed in
Refs.~\cite{Fabbri:2025faf,Rinaldi:2025evs} for population studies of CBs. Here, we first augment a base waveform model with
flexible corrections, inferred jointly with the source parameters.
We then remap these corrections onto specific waveform models,
which can be alternative vacuum-GR templates, waveforms with
environmental effects, or in beyond-GR theories. This
provides constraints on their parameters and a measure of their
goodness of fit at a much lower computational cost. A direct analysis
can then be carried out as a final step for the few models that the
remapping identifies as adequate.

Similar ideas have been explored in
Refs.~\cite{Pompili:2024yec,Mezzasoma:2025moh,Bachhar:2024olc},
where deviations from the base waveform are constructed from
calibration parameters that improve the agreement between approximate
models and numerical-relativity simulations. In our approach, the
deviations are inferred directly from the data. More closely related
to this approach, Refs.~\cite{Kumar:2025nwb,Kumar:2026ckp} recently
constrained independent cubic-spline corrections to the waveform
amplitude and phase, defined on a fixed frequency grid. Here, we investigate different ways of modeling
these deviations and provide a practical framework to perform the
remapping onto physical models.

This paper is organized as follows. Section~\ref{sec:envelope}
presents the waveform augmentation and flexible reconstruction.
Section~\ref{sec:remapping} describes the remapping onto target
models and the goodness-of-fit statistic. We validate the method
on simplified LISA signals in Sec.~\ref{sec:toy} and apply it to
massive black-hole binaries with the full LISA response in
Sec.~\ref{sec:lisa}. Section~\ref{sec:discussion} discusses the
implications. Unless stated otherwise, we use geometric units,
$G = c = 1$.

\section{Waveform augmentation}
\label{sec:envelope}

The Fourier-domain waveform can be decomposed into harmonics,
each characterized by an amplitude and a phase,
\begin{equation}\label{eq:wvf}
    h(f)=\sum_{\ell m} A_{\ell m}(f)\,e^{i\Psi_{\ell m}(f)}.
\end{equation}
We augment a reference waveform, hereafter referred to as the
\textit{base} waveform, which in this work describes binaries in
vacuum GR, by introducing amplitude and phase corrections to each harmonic:
\begin{align}
    A_{\ell m}(f)&=A_{\ell m,0}(f)\,[1+\delta A_{\ell m}(f)],
    \label{eq:delta_a}\\
    \Psi_{\ell m}(f)&=\Psi_{\ell m,0}(f)+\delta\Psi_{\ell m}(f).
    \label{eq:delta_psi}
\end{align}
To accommodate deviations whose frequency dependence is not known
{a priori}, we describe these corrections with flexible
functional representations, such as splines. In this work, we
investigate two complementary approaches to constructing such
corrections.

\subsection{Flux-based augmentation}
\label{sec:flux}

In the first approach, the phase and amplitude corrections are
derived self-consistently from a modification to the energy flux
governing the orbital evolution of a binary. Assuming that the
deviation affects the dissipative dynamics of the binary without
modifying its binding energy, the stationary-phase approximation provides a
direct relation between the flux deviation and the Fourier-domain
phase and amplitude corrections. This approach is therefore
particularly well suited to capturing deviations arising during
the inspiral.

We parametrize the deviation from the vacuum-GR energy flux as
\begin{equation}
    \mathcal{F}(f)
    =\mathcal{F}_{0}(f)\,[1+\delta\mathcal{F}(f)].
    \label{eq:flux_def}
\end{equation}
The inspiral obeys the energy balance equation
$\dot E=-\mathcal{F}$, where $E$ is the binding energy of
the binary. Denoting by $f_{\rm CB}$ the GW
frequency of the dominant $(2,2)$ harmonic, its evolution is
given by
\begin{equation}
    \dot f_{\rm CB}
    =-\frac{\mathcal{F}}{\mathrm{d}E/\mathrm{d}f_{\rm CB}}.
    \label{eq:fdot}
\end{equation}
If the binding energy is the same with respect to vacuum GR, the frequency
derivative inherits the modification to the flux directly,
\begin{equation}
    \dot f_{\rm CB}
    =\dot f_{\rm CB,0}\,[1+\delta\mathcal{F}(f_{\rm CB})],
    \label{eq:fdot_dF}
\end{equation}
where $\dot f_{\rm CB,0}$ denotes the frequency derivative in
vacuum GR. This construction applies to quasi-circular, non-precessing
binaries. However, it could be generalized, for instance
by introducing flexible corrections to both the energy and
angular-momentum fluxes for eccentric binaries%
~\cite{Peters:1964zz,Yunes:2009yz}, or by applying the augmentation
to the modes defined in the co-precessing frame of precessing
binaries%
~\cite{Schmidt:2012rh,Hannam:2013oca,Roy:2025gzv,Pompili:2025cdc}.

Within the stationary-phase approximation~\cite{Thorne1987},
the Fourier-domain phase curvature satisfies
$\Psi_{\ell m}''=2\pi/\dot f_{\ell m}$, while the
Fourier-domain amplitude scales as $\dot f_{\ell m}^{-1/2}$,
assuming that the time-domain mode amplitudes are also
unchanged with respect to the base waveform. For quasi-circular,
non-precessing binaries, the frequency of the $(\ell,m)$ harmonic satisfies
$f_{\ell m}=mf_{\rm CB}/2$. Consequently,
\begin{equation}
    \dot f_{\ell m,0}(f)
    =\frac{m}{2}\dot f_{\rm CB,0}\left(\frac{2f}{m}\right).
    \label{eq:fdot_lm}
\end{equation}
The phase and amplitude corrections are then given by
\begin{align}
    &\delta\Psi_{\ell m}(f) =\nonumber\\
    &-2\pi
    \int_f^{f_{{\rm cut},\ell m}}\!\mathrm{d}f'
    \int_{f'}^{f_{{\rm cut},\ell m}}\!
    \frac{\mathrm{d}f''}{\dot f_{\ell m,0}(f'')}
    \frac{\delta\mathcal{F}(2f''/m)}
    {1+\delta\mathcal{F}(2f''/m)},
    \label{eq:dPsi_from_dF}\\
    &\delta A_{\ell m}(f)
    =\frac{1}{\sqrt{1+\delta\mathcal{F}(2f/m)}}-1,
    \label{eq:dA_from_dF}
\end{align}
where $f_{{\rm cut},\ell m}=(m/2)f_{\rm cut}$ is a cutoff frequency
where the correction vanishes. The corrections to all harmonics can
be obtained from those of the dominant harmonic through
\begin{align}
    \delta\Psi_{\ell m}(f)
    &=\frac{m}{2}\delta\Psi_{22}\left(\frac{2f}{m}\right),\\
    \delta A_{\ell m}(f)
    &=\delta A_{22}\left(\frac{2f}{m}\right).
\end{align}

In practice, we compute these corrections using the
leading-order quadrupole prediction for the frequency evolution,
\mbox{$\dot f_{\rm CB,0}=(96/5)\pi^{8/3}
\mathcal{M}^{5/3}f_{\rm CB}^{11/3}$}.
The resulting phase and amplitude corrections, given by
Eqs.~\eqref{eq:dPsi_from_dF} and \eqref{eq:dA_from_dF},
are then applied to full inspiral-merger-ringdown waveforms
through Eqs.~\eqref{eq:delta_a} and \eqref{eq:delta_psi}.
We use the PhenomHM waveform model%
~\cite{Husa:2015iqa,Khan:2015jqa,London:2017bcn} and adopt
\mbox{$f_{\rm cut}=0.018/M$}, corresponding to the end
of the inspiral region of the dominant harmonic. The deviations
are thus restricted to the inspiral, while the merger and
ringdown retain their vacuum-GR description.

By integrating the phase correction downwards from the
cutoff frequency, we impose
$\delta\Psi_{\ell m}(f_{{\rm cut},\ell m})=0$ and
$\delta\Psi_{\ell m}'(f_{{\rm cut},\ell m})=0$.
These boundary conditions ensure the continuity of both the
phase and its first derivative at the cutoff frequency,
as in other parametrized tests of GR%
~\cite{Li:2011cg,Meidam:2017dgf,LIGOScientific:2026fcf}.
They also fix the two integration constants, removing
the freedom to add constant and linear contributions to the
phase correction, which would otherwise be degenerate with
the reference phase and time of the waveform. This construction
is similar in spirit to that adopted in the so-called
Flexible-Theory-Independent framework adopted in LVK
analysis~\cite{Mehta:2022pcn}. Unlike the phase correction, the
amplitude correction does not generally vanish at the cutoff
frequency. We therefore taper it to zero just below the cutoff,
which avoids interpolation artifacts in the waveform generator.

\subsection{Agnostic augmentation}

To accommodate deviations that are not necessarily associated
with modifications to the dissipative inspiral dynamics, a more
agnostic approach consists in treating the amplitude and phase
corrections, $\delta A_{\ell m}$ and $\delta\Psi_{\ell m}$,
as independent functions. The main drawback of this approach
is the potentially large number of degrees of freedom required
to describe independent corrections to all harmonics. A more
economical alternative is introducing a single
amplitude and phase correction directly in the full waveform, 
\begin{equation}
    h(f)=A_0(f)[1+\delta A(f)]
    e^{i[\Psi_0(f)+\delta\Psi(f)]},
    \label{eq:delta_wvf_tot}
\end{equation}
where $A_0$ and $\Psi_0$ are the amplitude and phase of the
total base waveform. Although these generic corrections are
harder to directly relate to a modification of the binary dynamics,
since they mix contributions from different harmonics, this approach
may be particularly efficient when the primary objective is to
capture deviations from the base waveform rather than to identify
their physical origin. This is especially relevant in the context
of the LISA Global Fit, where absorbing waveform inaccuracies
may prevent them from biasing the reconstruction of other
sources or of the instrumental noise, trading off measurement
precision for accuracy.

In this work, we investigate the simplified case in which
only the dominant $(2,2)$ harmonic is included and only
phase corrections are considered. In this limit, augmenting
individual harmonics or the total waveform is equivalent.
Our objective is to explore the potential of this approach
as a first step toward a more generic waveform augmentation
strategy.

Inspired by the flux-based construction, we parametrize
fractional deviations to the second derivative of the phase,
rather than deviations to the phase itself. We define
\begin{equation}
    \delta_\kappa(f)
    =\frac{\delta\Psi''(f)}{\Psi_0''(f)},
    \label{eq:delta_kappa}
\end{equation}
where $\Psi_0''=2\pi/\dot f_{\rm CB,0}$ is the vacuum-GR
phase curvature within the stationary-phase approximation.
This choice is motivated by the relation between the phase
curvature and the energy flux during the inspiral.
Differentiating Eq.~\eqref{eq:dPsi_from_dF} twice with respect
to frequency yields, for the dominant harmonic,
\begin{equation}
    \delta_\kappa(f)
    =\frac{1}{1+\delta\mathcal{F}(f)}-1
    \simeq-\delta\mathcal{F}(f),
    \label{eq:psi2_flux}
\end{equation}
where the latter relation holds to first order in the flux
deviation.

Both $\delta_\kappa$ and $\delta\mathcal{F}$ are local
quantities in frequency and are independent of the reference
time and phase of the waveform, which enter the Fourier-domain
phase only through linear and constant terms, respectively.
Furthermore, normalizing the phase-curvature correction by
its vacuum-GR value removes the characteristic scale of the
phase curvature, which depends on the binary parameters and
scales as $f^{-11/3}$ at leading order. As a result, within
the flux-based construction, $\delta_\kappa$ depends solely
on $\delta\mathcal{F}$, and a power-law deviation in one
translates, to first order, into a power-law deviation in
the other with the same exponent and opposite sign.
More generally, a reconstructed fractional phase-curvature
deviation can be mapped onto an effective flux deviation
through the exact relation
\begin{equation}
    \delta\mathcal{F}(f)
    =-\frac{\delta_\kappa(f)}{1+\delta_\kappa(f)}.
    \label{eq:flux_from_psi2}
\end{equation}
Unlike the flux-based augmentation, however, the agnostic
approach does not enforce a relation between the phase and
amplitude corrections. When combined with an independent
flexible representation of the amplitude correction, this
parametrization therefore retains the physical interpretability
of the flux-based approach for deviations arising from the
dissipative inspiral dynamics, while allowing for more general
deviations, including those affecting the merger and ringdown.

In practice, we directly parametrize $\delta_\kappa(f)$
and reconstruct the phase correction through
\begin{equation}
    \delta\Psi(f)
    =\int_f^{f_{\rm ref}}\!\mathrm{d}f'
    \int_{f'}^{f_{\rm ref}}\!\mathrm{d}f''\,
    \Psi_0''(f'')\,\delta_\kappa(f''),
    \label{eq:dPsi_from_dPsi2}
\end{equation}
where $f_{\rm ref}$ is the frequency at which we impose
$\delta\Psi(f_{\rm ref})=\delta\Psi'(f_{\rm ref})=0$.
Similarly to the flux-based approach, we use the leading-order
quadrupole prediction for $\Psi_0''$ when computing the phase
correction. Beyond the inspiral, this quantity serves as a
reference scale rather than as a physical description of
the phase curvature.

While Eq.~\eqref{eq:delta_wvf_tot} augments the waveform
in a similar fashion to the approach of
Ref.~\cite{Kumar:2025nwb}, our implementation differs in
parametrizing fractional deviations to the phase curvature
rather than deviations to the phase itself. In addition to
facilitating the physical interpretation of deviations
arising during the inspiral, this construction removes
the exact degeneracies with the reference time and phase
through the choice of integration constants, as discussed
in Sec.~\ref{sec:flux}.

\subsection{Flexible modeling}
\label{sec:spline}

We represent both the fractional flux deviation
$\delta\mathcal{F}$ and the fractional phase-curvature deviation
$\delta_\kappa$ using splines through free knots,
$\{(\log_{10}f_j,y_j)\}_{j=1}^N$. The lower bound of the region
where we spline is free. In the flux-based approach,
we introduce an additional knot at the cutoff frequency,
$(\log_{10}f_{\rm cut},y_R)$, which sets the upper bound on the
frequencies of the free knots. In the agnostic approach, no
such fixed knot is introduced, and both boundaries of the
frequency interval spanned by the spline are free parameters.
In both approaches, the frequencies and amplitudes of the free
knots are sampled, allowing the resolution of the spline to
adapt to the regions of the signal where the data are most
informative. We denote by $n+1$ the total number of knots.

For both approaches, we sample the knot amplitudes in the
coordinate
\begin{equation}
    y=\operatorname{asinh}\left(\frac{O}{s}\right),
    \label{eq:asinh}
\end{equation}
where $O=\delta\mathcal{F}$ or $\delta_\kappa$, depending on
the augmentation considered, and $s$ sets the transition
scale of the parametrization. This coordinate is approximately
linear for $|O|\ll s$ and logarithmic in the magnitude of the
deviation for $|O|\gg s$, while preserving its sign. It thus
allows us to accommodate deviations spanning several orders
of magnitude without introducing a singularity at zero.
We interpolate the knot amplitudes in this transformed
coordinate and recover the deviation through
$O(f)=s\sinh[y(f)]$. We obtain a sensible value of $s$ based
on the data as described in the next section.

We use Akima splines~\cite{Akima:1970}, which have also been
employed to model the LISA instrumental
noise~\cite{Santini:2025iuj,Hoy:2026zly}, including in the presence
of stochastic GW backgrounds~\cite{Santini:2025iuj}.
Akima splines are piecewise cubic polynomials with a continuous
first derivative, where the slope at each knot is a weighted average of
the slopes of the two adjacent segments, so that the curve between
two knots depends only on a few nearby ones. Compared to conventional
cubic splines which require a continuous second derivative and
therefore couple all knots, Akima splines are less susceptible to
spurious oscillations and overshooting between unevenly spaced knots.

We adopt uniform priors on the knot amplitudes in the
physical deviation $O$, rather than in the transformed
coordinate $y$, over the interval $|O|\leq 1$. We additionally
require $-1<O\leq 1$ throughout the frequency band, not only
at the knots. This condition prevents large excursions
between closely spaced knots in regions where the data
provide weak constraints. In the flux-based approach, the
lower bound additionally ensures that the chirp rate remains
positive. In the agnostic approach, these bounds instead
limit the magnitude of the phase-curvature correction
relative to the reference scale.

The frequencies of the free knots are assigned a uniform
prior in $\log_{10}f$ over the interval
$[f_{\rm min},f_{\rm cut}]$ in the flux-based approach,
and $[f_{\rm min},f_{\rm max}]$ in the agnostic approach,
where $f_{\rm max}$ denotes the upper edge of the analysis
band. In both cases, we impose a minimum separation of $0.05$ dex
between consecutive free knots. Since $f_{\rm cut}$ depends on
the total mass of the binary, we explicitly normalize the conditional
prior on the knot frequencies for each draw of the binary
parameters, avoiding a modification of their marginal prior.

Finally, neither augmentation strategy is intrinsically
tied to the use of Akima splines. Alternative flexible
representations, such as Gaussian processes%
~\cite{Moore:2014pda,Moore:2015sza}, could be employed without modifying
the mapping from the flux or phase-curvature deviations to
the waveform corrections described in the previous sections.

\subsection{Bayesian analysis}
\label{sec:sampling}

We denote by $\gamma$ the parameters describing the flexible
reconstruction, namely the knot coordinates $(\log_{10}f_j,y_j)$
and, in the $\delta\mathcal{F}$ parametrization, the amplitude $y_R$
at the cut frequency. We collectively denote the binary parameters
by $\theta$. Given the data $d$ and a joint prior
$\pi(\theta,\gamma)$, the posterior distribution is given by Bayes' theorem,
\begin{equation}\label{eq:nonparbayes}
    p(\theta,\gamma|d) =
    \frac{p(d|\theta,\gamma)\,\pi(\theta,\gamma)}{p(d)}.
\end{equation}
Assuming stationary Gaussian noise, the likelihood reads
\begin{equation}\label{eq:gwlikelihood}
    p(d|\theta,\gamma) \propto
    \exp\left[-\frac{1}{2}
    \langle d-h(\theta,\gamma)|d-h(\theta,\gamma)\rangle\right],
\end{equation}
where $h(\theta,\gamma)$ is the waveform including the modifications
described in the previous sections and $\langle .| .\rangle$
denotes the usual noise-weighted inner product. We jointly infer the binary parameters and the waveform modifications
using the parallel-tempered ensemble Markov chain Monte Carlo (MCMC)
sampler \texttt{Eryn}~\cite{Karnesis:2023ras}.

In this work, we keep the number of knots, $n+1$, fixed in each run
and explore different values across runs, although the reversible-jump
capabilities of \texttt{Eryn} would allow us to infer the number of
knots jointly with the other parameters. We discuss this possibility
further in the conclusions. The appropriate amplitude scale $s$
in sampled amplitude coordinate~\eqref{eq:asinh} is determined
from the data from a first exploratory run with a large number of
temperatures. Based on the resulting posterior, we set $s$ to twice
the median, across the frequency band, of the posterior width of
the reconstructed deviation.

At each iteration, we choose with equal probability between three
types of proposal: an affine-invariant stretch move acting on the
binary parameters~\cite{Goodman:2010dyf,Foreman-Mackey:2012any},
a Gaussian proposal acting on an individual knot (or on $y_R$),
and a succession of stretch moves acting first on the binary
parameters and then jointly on all the knots. We assess convergence
by requiring the length of the chains to exceed 50 integrated
autocorrelation times.

\section{Remapping formalism}
\label{sec:remapping}

\begin{table}[t]
\caption{Main variables used in the remapping formalism.}
\label{tab:remap_vars}
\begin{ruledtabular}
\begin{tabular}{ll}
$\gamma$, $\theta_{\gamma}$ & Flexible reconstruction and its binary parameters \\
$\lambda$, $\theta_{\lambda}$ & Target model and its binary parameters \\
$O$ & Comparison observable  \\
$\bar{B}_i$, $\bar{O}_i$ & Comparison grid of $n$ points and reconstruction \\
$\omega_i$ & Normalized weight of draw $i$, $\propto 1/\pi_{\rm ind}$ \\
$\mu_i$, $C_i$ & Mean and covariance of the reconstruction \\
$\Delta_i$, $Q_i$ & Residual and its squared Mahalanobis distance \\
$\tilde Q$ & Weighted median of $Q_i$ over the draws \\
$\sigma$ & Tolerance, scaling the covariance by $\sigma^2$ \\
$Q_0$, $\sigma_0$ & Weighted median of $Q$ about $\mu_i$; $\sigma_0^2=Q_0/n$ \\
$R$ & Goodness-of-fit statistic, $\tilde Q(\hat\lambda)/Q_0$ \\
\end{tabular}
\end{ruledtabular}
\end{table}
\subsection{General formalism}
\label{sec:remap_general}

We now discuss how the flexible reconstruction can be remapped
onto a specific physical model, which we refer to as the
\emph{target} model. The remapping can be performed on any observable
$O$ that can be evaluated from both the flexible reconstruction
and the target model. For instance, one may compare the
fractional flux deviation $\delta\mathcal{F}$, the fractional
phase-curvature deviation $\delta_\kappa$, or the phase
correction $\delta\Psi$ itself.

We denote by $\gamma$ and $\theta_\gamma$ the parameters of
the flexible reconstruction and the binary parameters inferred
in the flexible analysis, respectively. Similarly, we denote
by $\lambda$ and $\theta_\lambda$ the parameters of the target
model and its binary parameters. The binary parameters inferred
with the two models do not need to coincide. We also introduce
auxiliary parameters $\xi$ controlling the remapping, such as
the tolerance between the flexible reconstruction and the
target-model prediction. The notation used throughout this
section is summarized in Table~\ref{tab:remap_vars}.

We define the remapped likelihood of the target model as
\begin{equation}
    p(d|\lambda,\theta_\lambda,\xi)
    =
    \int p(d|\theta_\gamma,\gamma)\,
    p(\theta_\gamma,\gamma|\lambda,\theta_\lambda,\xi)\,
    \mathrm{d}\theta_\gamma\,\mathrm{d}\gamma ,
    \label{eq:remap_likelihood}
\end{equation}
where the first factor is the likelihood used in the flexible
analysis and the second is the \emph{remapping kernel}, which
describes how a signal predicted by the target model can be
represented within the flexible waveform family. This kernel
can be factorized as
\begin{equation}
    p(\theta_\gamma,\gamma|\lambda,\theta_\lambda,\xi)
    =
    p(\gamma|\theta_\gamma,\lambda,\theta_\lambda,\xi)\,
    p(\theta_\gamma|\lambda,\theta_\lambda,\xi).
    \label{eq:remapping}
\end{equation}
The two factors account for the agreement between the deviations
predicted by the two models and the mapping between their
binary parameters, respectively.

We then use Bayes' theorem to express the likelihood of the flexible analysis in terms of the posterior on the parameters of the flexible analysis, $p(\theta_{\gamma},\gamma|d)$, and the priors used in that analysis, $\pi_1(\theta_{\gamma},\gamma)$. The reconstruction parameters set a comparison grid $\bar{B}(\gamma)$, for instance the midpoints between knots, and the values $\bar{O}(\gamma)$ on it, with an induced prior
\mbox{$\pi_1(\bar B,\bar O|\theta_\gamma)
=\pi_1(\bar O|\bar B,\theta_\gamma)
\pi_1(\bar B|\theta_\gamma)$}\footnote{The replacement of $\pi_1(\gamma|\theta_\gamma)$ by the
induced prior in the integral can be formally justified by
introducing the deterministic mapping
$\pi(\bar B,\bar O|\gamma)=
\delta[\bar B-\bar B(\gamma)]
\delta[\bar O-\bar O(\gamma)]$
and preserving the conditional prior on the remaining
reconstruction degrees of freedom.}. We discuss in  Sec.~\ref{sec:remap_impl} how to compute the induced prior on the compared values. The remapping acts only on the compared values, preserving the priors of the flexible analysis on the grid, $\pi_1(\bar{B}|\theta_{\gamma})$. Thus, this term cancels with the one in denominator coming from using the chain rule on $p(\theta_{\gamma},\gamma|\lambda,\theta_{\lambda},\xi)$. We obtain
\begin{align}
&p(d|\lambda,\theta_{\lambda},\xi)
=
p_1(d)
\int
\frac{
p(\theta_{\gamma},\gamma|d)
}{
\pi_1(\theta_{\gamma})\,
\pi_1\big(\bar{O}(\gamma)|\bar{B}(\gamma),\theta_{\gamma}\big)
}
\nonumber\\
&\;\;\times
p\big(
\bar{O}(\gamma)
\,\big|\,
\bar{B}(\gamma),
\theta_{\gamma},
\lambda,
\theta_{\lambda},
\xi
\big)
p(\theta_{\gamma}|\lambda,\theta_{\lambda},\xi)\,
{\rm d}\theta_{\gamma}\,{\rm d}\gamma ,
\end{align}
where $p_1(d)$ is the evidence of the flexible analysis. Given $N_s$ posterior
draws $(\theta_{\gamma,i},\gamma_i)$ of the flexible analysis, this integral is
estimated as
\begin{equation}
p(d|\lambda,\theta_{\lambda},\xi)
\approx
\frac{p_1(d)}{N_s}\sum_{i=1}^{N_s} w_i(\lambda,\theta_{\lambda},\xi),
\label{eq:mc_estimator}
\end{equation}
with the per-draw weight
\begin{align}
w_i(\lambda,\theta_{\lambda},\xi)
\!=
&\frac{
p\big(\bar{O}(\gamma_i)\big|\bar{B}(\gamma_i),\theta_{\gamma,i},\lambda,\theta_{\lambda},\xi\big) p(\theta_{\gamma,i}|\lambda,\theta_{\lambda},\xi)
}{
\pi_1\big(\bar{O}(\gamma_i)\,\big|\,\bar{B}(\gamma_i),\theta_{\gamma,i}\big) \pi_1(\theta_{\gamma,i})
}
.
\label{eq:mc_weight}
\end{align}

The key ingredient of the remapping is the first factor
in the numerator of Eq.~\eqref{eq:mc_weight}, quantifying
the agreement between the reconstructed observable and the
target-model prediction. We model this factor as a multivariate
Gaussian centered on the target-model prediction,
\begin{align}
    &p(\bar O_i|\bar B_i,\theta_{\gamma,i},
    \lambda,\theta_\lambda,\xi)
   =
    \frac{
    \exp\left[-\Delta_i^{\rm T}C_i^{-1}\Delta_i/
    (2\sigma^2)\right]}
    {\sqrt{\det(2\pi\sigma^2 C_i)}},
    \label{eq:gaussianproc}
\end{align}
where
\begin{equation}
    \Delta_i=
    \bar O_i-\hat O(\bar B_i,\theta_\lambda,\lambda),
\end{equation}
and $C_i$ is the covariance of the reconstructed observable
evaluated on the comparison grid $\bar B_i$. This is the covariance,
across the posterior draws of the flexible analysis, of the values
of $O$ at the comparison points of draw $i$, which is estimated once
from these draws. Its explicit expression is given in
Eqs.~\eqref{eq:cov_grid}--\eqref{eq:cov_interp} of
Sec.~\ref{sec:remap_impl}. The tolerance
parameter $\sigma$ belongs to the set $\xi$ and is inferred
jointly with the target-model parameters. Using the full
covariance of the reconstruction accounts for correlations
between the compared values and naturally gives more weight
to the most precisely constrained features of the
reconstruction. The covariance $C_i$ is estimated from the same
posterior that provides the compared values. The draws are reweighted to
remove the prior induced on the compared values
(Eqs.~\eqref{eq:omega} and~\eqref{eq:cov_grid}), so that $C_i$
describes the width and correlations of the likelihood of the flexible
analysis at the comparison points. It plays the role of the
measurement uncertainty of the reconstruction, and the kernel measures
the misfit of the target model in units of this uncertainty. In the
Gaussian limit of App.~\ref{app:gaussian_limit}, this is the metric in
which the remapping recovers the likelihood of a direct analysis.
Only the relative scales and correlations imprinted in $C_i$ enter the results, since its overall
scale is absorbed by $\sigma$ and cancels in the goodness-of-fit
statistic of Sec.~\ref{sec:remap_goodness}.

The second factor in the numerator of Eq.~\eqref{eq:mc_weight}
describes the mapping between the binary parameters inferred
with the two models. The simplest prescription is
\begin{equation}
    p(\theta_\gamma|\lambda,\theta_\lambda,\xi)
    =
    \delta(\theta_\gamma-\theta_\lambda),
    \label{eq:delta_mapping}
\end{equation}
which assumes that both models recover the same binary
parameters. If the binary parameters are assigned the same
prior in both analyses, we can marginalize analytically over
$\theta_\lambda$
\begin{equation}
    p(d|\lambda,\xi)
    \approx
    \frac{p_1(d)}{N_s}
    \sum_{i=1}^{N_s}
    \frac{
    p(\bar O_i|\bar B_i,\theta_{\gamma,i},\lambda,\xi)}
    {\pi_1(\bar O_i|\bar B_i,\theta_{\gamma,i})}.
    \label{eq:mc_estimator_delta}
\end{equation}
The target-model prediction is then evaluated at the binary
parameters of each posterior draw, propagating their
uncertainties and correlations with the flexible reconstruction
into the remapped posterior.

Defining the squared Mahalanobis distance of the residual $\Delta_i$,
\begin{equation}
    Q_i(\lambda)=\Delta_i^{\rm T}C_i^{-1}\Delta_i.
    \label{eq:mahalanobis}
\end{equation}
the logarithm of the Gaussian conversion kernel reads
\begin{equation}
    \ln K_i(\lambda,\sigma)
    =
    -\frac{Q_i(\lambda)}{2\sigma^2}
    -n\ln\sigma
    -\frac{1}{2}\ln\det(2\pi C_i),
    \label{eq:kernel}
\end{equation}
where $n$ is the number of comparison points, which is the same for all posterior draws. Defining the normalized weights, \begin{equation}
    \omega_i=
    \frac{\pi_{{\rm ind},i}^{-1}}{\sum_{j=1}^{N_s}\pi_{{\rm ind},j}^{-1}},
    \qquad
    \pi_{{\rm ind},i}=\pi_1(\bar O_i|\bar B_i,\theta_{\gamma,i}),
    \label{eq:omega}
\end{equation}
the remapping likelihood is, up to factors independent of $\lambda$ and $\sigma$, the mean of the conversion kernels over the draws weighted by the prior weights:
\begin{equation}
    p(d|\lambda,\sigma) \propto \operatorname{Mean}_{\omega}[K_i(\lambda,\sigma)]. \label{eq:mean_remapping}
\end{equation}

This prescription is particularly useful when the target
model is well represented within the flexible waveform family.
A simple example is a power-law correction to the energy flux,
\begin{equation}
    \delta\mathcal{F}_\lambda(f)
    =
    \delta\mathcal{F}_{\rm piv}
    \left(\frac{f}{f_{\rm piv}}\right)^{2n_{\rm PN}/3},
    \label{eq:powerlaw_pivot}
\end{equation}
with $\lambda=(\delta\mathcal{F}_{\rm piv},n_{\rm PN})$, where
$\delta\mathcal{F}_{\rm piv}$ is the amplitude of the
deviation at a fixed reference frequency $f_{\rm piv}$,
and $n_{\rm PN}$ is the PN order at which the deviation enters
relative to the leading-order flux, since $f^{2/3}\propto v^2$,
with $v$ the orbital velocity. A negative $n_{\rm PN}$ thus
describes a deviation that grows toward low frequencies. We use
this definition of $n_{\rm PN}$ throughout.
The same model can be compared with a reconstruction of
$\delta_\kappa$ through Eq.~\eqref{eq:psi2_flux}, or with
a reconstruction of the phase correction through
Eq.~\eqref{eq:dPsi_from_dF}.

More generally, the flexible reconstruction may absorb part
of the deviation into the binary parameters, particularly
the masses and spins, leading to different estimates of
these parameters in the flexible and target-model analyses.
Such differences could be accommodated by introducing a
broader parameter-mapping kernel, for instance a multivariate
Gaussian with a covariance controlled by $\xi$.
In this work, we restrict ourselves to the delta-function
mapping of Eq.~\eqref{eq:delta_mapping}.

As we discuss in App.~\ref{app:mean_remap}, Eq.~\eqref{eq:gaussianproc}
is maximized in the limit $\Delta\rightarrow 0$ and $\sigma\rightarrow 0$, corresponding to the case where the target model reproduces the flexible reconstruction exactly, with a vanishing tolerance. In this limit, the Gaussian conversion kernel approaches a delta distribution centered on the
target-model prediction, forcing exact agreement between the
reconstructed and predicted values of the comparison observable at every comparison point. This gives our framework an important consistency
property: with infinitely many posterior draws and consistent priors, remapping onto the flexible model itself recovers the original posterior. More generally, if the flexible reconstruction can capture the deviations predicted by the target model, and the comparison points are numerous enough to identify the deviation, the two-step procedure should recover the posterior of a direct analysis with the target model.

We also explored the use of a Student-$t$ distribution for the remapping but found no appreciable improvement over the Gaussian kernel. In App.~\ref{app:student_remapping}, we complement these empirical findings with an analytical investigation, explaining why little improvement is expected when the target model accurately describes the reconstructed observable and identifying the circumstances under which the two prescriptions may yield different results. We therefore restrict ourselves to the Gaussian kernel throughout this work. Furthermore, the goodness-of-fit diagnostics introduced in the next section allow us to assess the agreement between the target model and the flexible reconstruction while accounting for possible departures from Gaussianity.

\subsection{Median-based remapping and goodness of fit}
\label{sec:remap_goodness}

In practice, with a finite number of posterior draws, the mean over realizations of the flexible reconstruction in
Eq.~\eqref{eq:mc_estimator_delta} can be dominated by a few flexible reconstructions that happen to lie particularly close to the target-model prediction. As discussed in App.~\ref{app:median_remap}, this can prevent convergence as the number of draws increases, leading to large sampling fluctuations and artificially narrow remapped posteriors. To mitigate this problem, we use the median over realizations instead. All the remapped results of Secs.~\ref{sec:toy} and~\ref{sec:lisa} are obtained with this median-based procedure.

We construct the median-based remapping likelihood by
replacing the weighted mean in Eq.~\eqref{eq:mean_remapping}
with the weighted median,
\begin{equation}
    \mathcal{L}_{\rm remap}(\lambda,\sigma)
    \propto \operatorname{Med}_{\omega}[K_i(\lambda,\sigma)].
    \label{eq:median_likelihood}
\end{equation}
The remapped posterior on the parameters of the target model and on the tolerance is then
\begin{equation}
    p_{\rm remap}(\lambda,\sigma|d)\propto
    \pi(\lambda)\,\pi(\sigma)\,
    \mathcal{L}_{\rm remap}(\lambda,\sigma),
    \label{eq:remap_posterior}
\end{equation}
where $\pi(\lambda)$ and $\pi(\sigma)$ are the priors on the target-model parameters and on the tolerance. We sample this posterior jointly in $\lambda$ and $\sigma$, adopting a log-uniform prior on $\sigma$. In practice, we compute the median by identifying the central value of the ordered samples. For an even number of samples, we take the arithmetic mean of the two central values.

In practice, the determinants of the covariance matrices
$C_i$ vary little across draws, and the corresponding factors
act approximately as an overall normalization constant.
Defining the weighted median of the squared Mahalanobis
distances,
\begin{equation}
    \tilde Q(\lambda)
    =\operatorname{Med}_{\omega}[Q_i(\lambda)],
    \label{eq:median_misfit}
\end{equation}
we can approximate the remapping likelihood as
\begin{equation}
    \mathcal{L}_{\rm remap}(\lambda,\sigma)
    \sim
    \sigma^{-n}
    \exp\left[-\frac{\tilde Q(\lambda)}{2\sigma^2}\right].
    \label{eq:median_likelihood_approx}
\end{equation}
We use this approximation to motivate the goodness-of-fit
diagnostics introduced below, while retaining the full
kernels in the numerical evaluation of the remapping
likelihood.

The tolerance $\sigma$ provides a natural measure of how well the target model describes the flexible reconstruction. Its best-fit value satisfies
\begin{equation}
    \hat\sigma^2 \simeq \frac{\tilde Q(\hat\lambda)}{n},
    \label{eq:sigma_hat}
\end{equation}
where $\hat\lambda$ denotes the target-model parameters that minimize $\tilde Q(\lambda)$. The best-fit tolerance therefore quantifies the typical misfit per comparison point in units of the covariance of the reconstruction. As we discuss in App.~\ref{app:median_remap}, when using the median rather than the mean, a good reconstruction is expected to have $\hat{\sigma}\sim 1$ instead of $\hat{\sigma} \rightarrow 0$.

The interpretation of this quantity, however, depends on the statistical properties of the reconstruction. To account for possible departures from Gaussianity, we evaluate the misfit of the target model against the intrinsic scatter of the flexible reconstruction around its own mean. Specifically, we define
\begin{align}
    R&=\frac{\tilde Q(\hat\lambda)}{Q_0},
    \label{eq:selfcal}\\
    Q_0&=
    \operatorname{Med}_{\omega}\left[
    (\bar O_i-\mu_i)^{\rm T}
    C_i^{-1}(\bar O_i-\mu_i)
    \right],
    \nonumber
\end{align}
where $\mu_i$ is the weighted mean of the reconstructed observable evaluated on the comparison grid $\bar B_i$, given explicitly in Eqs.~\eqref{eq:cov_grid}--\eqref{eq:cov_interp} of Sec.~\ref{sec:remap_impl}. Within the same approximation, $R\simeq
(\hat\sigma/\sigma_0)^2$, where $\sigma_0=(Q_0/n)^{1/2}$
is the reference tolerance associated with the intrinsic
scatter of the reconstruction. By construction, this diagnostic does not rely on the assumption that the reconstructed observable follows a Gaussian distribution. Values of $R$ close to unity indicate that the typical discrepancy between the target model and the flexible reconstruction is comparable to the intrinsic scatter of the reconstruction, while $R\gg1$ indicates that the target model provides a poor description of the reconstructed observable. In App.~\ref{app:median_remap}, we provide further theoretical justification for the interpretation of $R$ as a goodness-of-fit statistic.

In the median-based remapping, one could also replace the
delta mapping of Eq.~\eqref{eq:delta_mapping} for the binary
parameters with a different mapping kernel, e.g., a Gaussian.
Each kernel $K_i$ would then be multiplied by the ratio of
the binary-parameter mapping kernel to the prior on the
binary parameters, as in Eq.~\eqref{eq:mc_weight}. The
remapping likelihood would be given by the weighted median
of these modified kernels. We leave this generalization to
future work. Here, we propose the median-based remapping
primarily as a means of identifying which target models
provide an adequate description of the signal. Joint
constraints on the target-model and binary parameters can
subsequently be obtained through a direct analysis.

\subsection{Implementation}
\label{sec:remap_impl}

A crucial aspect of the remapping is that the frequencies at which the flexible reconstruction and the target model are compared are determined by the inferred knot positions. As discussed in App.~\ref{app:effective_dimension}, increasing the number of comparison points beyond the effective number of degrees of freedom of the flexible reconstruction can lead to artificially tight constraints when using the median-based remapping. Moreover, since the knots tend to cluster in the frequency regions that the data constrain most tightly, the remapping naturally gives more weight to these regions. In practice, to avoid evaluating the reconstruction at the edges
of its support, we use the geometric midpoints between consecutive
spline knots, corresponding to the arithmetic means of their
logarithmic frequencies, as comparison points. In the flux-based
approach, the knot at the cutoff frequency is also included in
the construction of these midpoints. We additionally compare the flux
deviation at the cutoff frequency if the absolute value of its posterior
median exceeds the width of its 68\% credible interval. This
criterion is evaluated once using the marginalized posterior and
the resulting choice is applied to all posterior draws, ensuring
that the number of comparison points remains fixed throughout
the remapping. When the value at the cutoff is compared, the number
of compared values, denoted $n$ in Sec.~\ref{sec:remap_goodness}, is the
number of midpoints plus one.

The prior $\pi_1(\bar O|\bar B,\theta_\gamma)$ is induced
by the prior on the knot amplitudes at fixed knot frequencies
and binary parameters. We compute this prior numerically
using the change-of-variables formula, accounting for the
possibility that multiple sets of knot amplitudes yield
the same compared values. In particular, for a locally invertible map between the knot amplitudes and the compared values,
\begin{equation}
    \pi_1(\bar O|\bar B,\theta_\gamma)
    =
    \sum_m\frac{\pi_1(z_m|\bar B,\theta_\gamma)}
    {|\det J(z_m)|},
    \label{eq:preimages}
\end{equation}
where $z_m$ are the amplitude vectors that reproduce the
compared values and $J$ is the Jacobian of the transformation.
When the number of comparison points is smaller than the
number of knot amplitudes, we additionally marginalize
over the remaining degrees of freedom. This induced prior
is evaluated once for each posterior draw.

To estimate the covariance of the reconstruction on the
draw-dependent comparison grids, we first evaluate all
reconstructed curves on a common frequency grid of $N_{\rm g}$ points $f_g$,
uniformly spaced in $\log f$ between the lowest and the highest
of the compared midpoints of all the draws. When the flux deviation at
the cutoff is included in the comparison, it is treated
as an additional variable. We collect the values of draw $i$ in
the vector $X_i$, whose component $X_{ig}$ is the reconstructed
observable of that draw at $f_g$. We compute
the weighted mean $\mu$ and covariance $C$ of these values over
the draws, with the weights $\omega_i$ of Eq.~\eqref{eq:omega},
\begin{equation}
    \mu=\sum_{i=1}^{N_s}\omega_iX_i,
    \qquad
    C=\sum_{i=1}^{N_s}\omega_i\,(X_i-\mu)(X_i-\mu)^{\rm T},
    \label{eq:cov_grid}
\end{equation}
and interpolate
them onto each comparison grid using a linear interpolation
operator $P_i$,
\begin{equation}
    \mu_i=P_i\mu,\qquad C_i=P_iCP_i^{\rm T}.
    \label{eq:cov_interp}
\end{equation}
The operator $P_i$ is a matrix with $n$ rows, one for each compared
value of draw $i$, and as many columns as components of $X_i$, interpolated linearly in $\log f$.

We compute the Mahalanobis distances using the Cholesky
decomposition $C_i=L_iL_i^{\rm T}$,
\begin{equation}
    Q_i(\lambda)=|L_i^{-1}\Delta_i|^2.
\end{equation}
The covariance matrices and their Cholesky decompositions
are precomputed, making subsequent evaluations of the
remapping computationally inexpensive. We validate the
covariance estimates by checking that the whitened
reconstructions have approximately unit covariance and
that the results are insensitive to the resolution of
the common frequency grid (typically $\gtrsim 150$ points were enough for convergence).

\section{Validation on simplified signals} \label{sec:toy}

\subsection{Setup}

We start by demonstrating the capabilities of our flexible reconstruction and remapping procedure in a simplified setting. We generate mock LISA signals using the PhenomD waveform model~\cite{Husa:2015iqa,Khan:2015jqa},
adopting the sky- and polarization-averaged LISA sensitivity
curve of Ref.~\cite{Robson:2018ifk} and averaging the signal
amplitude over the binary inclination. We consider deviations
restricted to the inspiral and investigate our ability to
recover modifications entering at different PN orders. We also use this simplified setting to assess
the impact of the resolution of the flexible reconstruction,
controlled by the number of spline knots, on both the
reconstruction of the deviation and the subsequent remapping.

Inspired by the parametrized post-Einsteinian
framework~\cite{Yunes:2009ke}, we consider power-law
deviations of the form
\begin{equation}
    q(f)=A(\pi Mf)^{2n_{\rm PN}/3},
    \label{eq:powerlawmodel}
\end{equation}
where $M$ is the total mass of the binary and, as in
Eq.~\eqref{eq:powerlaw_pivot}, $n_{\rm PN}$ is the relative PN
order of the deviation. We consider
$n_{\rm PN}=-4,-1$ and $2$.
These correspond to specific physical cases: binaries surrounded by
circumbinary disks are subject to gravitational torques and accretion
effects that are commonly approximated by a $-4$PN correction to their
inspiral~\cite{Toubiana:2020drf,Garg:2024oeu, Garg:2024qxq}; the $-1$PN
case corresponds to dipolar radiation, which appears in theories beyond
GR where black holes carry scalar or vector charges~\cite{Yunes:2016jcc};
and the $2$PN case corresponds to a spin-induced quadrupole moment
different from that of a Kerr black hole in
GR~\cite{Poisson:1997ha,Krishnendu:2017shb}.

Following the agnostic augmentation introduced in
Sec.~\ref{sec:envelope}, we introduce these deviations
through corrections to the phase curvature,
\begin{equation}
    \delta\Psi''(f)
    =\Psi_0''(f)\,\delta_\kappa(f),
    \label{eq:toyrest}
\end{equation}
where $\Psi_0''$ is given by the leading-order quadrupole
prediction, as in the previous sections. In this simplified setting,
we restrict the deviations to the inspiral by introducing
a window function $W(f)$, such that
\begin{equation}
    \delta_\kappa(f)=W(f)q(f).
    \label{eq:toy_delta_kappa}
\end{equation}
From Eq.~\eqref{eq:psi2_flux}, we see that, for small
deviations and away from the taper, $q(f)\simeq
-\delta\mathcal{F}(f)$. A power-law deviation in the phase
curvature therefore corresponds, to first order, to a
power-law deviation in the energy flux with the same
exponent and opposite sign. We consider positive values
of $A$, corresponding, within the flux-based interpretation,
to a decrease in the chirp rate and hence to a slower
inspiral. However, consistently with the phase-only agnostic
augmentation considered in this work, we do not introduce
the corresponding amplitude correction.

Following the Flexible-Theory-Independent framework~\cite{Mehta:2022pcn}, we adopt a logistic
window function,
\begin{align}
    W(f)&=
    \left[
    1+\exp\left(
    \frac{v-v^{\rm taper}}{\Delta v^{\rm taper}}
    \right)
    \right]^{-1},
    \nonumber\\
    \Delta v^{\rm taper}
    &=\frac{128\pi\eta}{150}
    (v^{\rm taper})^6\mathcal{N}_{\rm GW},
    \label{eq:toy_window}
\end{align}
where $v=(\pi Mf)^{1/3}$, $\eta$ is the symmetric mass ratio, and $\mathcal{N}_{\rm GW}=1$, such that the
deviation is switched off over approximately one
GW cycle. We choose $v^{\rm taper}$ such
that $W=0.01$ at the end of the inspiral region of PhenomD,
$Mf_{\rm cut}=0.018$. Both the window function and the reference
phase curvature $\Psi_0''$ are recomputed for each draw
of the binary parameters. To keep the bounds on the frequencies of the free knots fixed in the simplified setting, we set the upper bound to the frequency at which $W=0.1$, computing the window function using the best-fitting base waveform to the injected signal. The minimum frequency of the free knots band is set to $0.25$ mHz for all binaries. Below it, the signal has negligible SNR and the knots' values sample the prior.

The binary parameters inferred in the flexible analysis
are
\begin{equation}
    \theta_\gamma=
    \{\mathcal{M},q,\chi_1,\chi_2,d_L,
    \phi_{\rm ref},t_{\rm ref}\},
\end{equation}
where $\mathcal{M}=M\,q^{3/5}/(1+q)^{6/5}$ is the chirp mass, $q$ the mass ratio,
$\chi_1$ and $\chi_2$ the dimensionless aligned spins,
$d_L$ the luminosity distance, and $\phi_{\rm ref}$ and
$t_{\rm ref}$ the reference phase and time. We tested the method across the parameter space, but for
simplicity, we present two systems that differ only in their
total mass: a heavier binary with $M=5\times 10^6 M_\odot$ and a lighter one with $M=5\times10^5 M_\odot$.
Both have mass ratio $q=2/3$ and aligned spins $\chi_1=0.9$ and
$\chi_2=0.8$. For each injection, the luminosity distance is
chosen such that the SNR is 700, which is well within the range of expected SNRs for LISA~\cite{LISA:2024hlh}.

To compare deviations entering at different PN orders on an equal
footing, we choose their amplitudes so that all of them are equally
distinguishable from GR. For each $n_{\rm PN}$, we fit the injected signal with the base waveform alone and define the residual SNR as
\begin{equation}
\rho_{\rm res}^{n_{\rm PN}}(A)=\min_{\theta}\,
    \big\|h_{\rm inj}(\theta_{\rm inj} ; A, n_{\rm PN})-h_{0}(\theta)\big\|,
    \label{eq:toy_residual_snr}
\end{equation}
where  $h_{\rm inj}(\theta_{\rm inj} ; A, n_{\rm PN})$ is the injected waveform, and \mbox{$\|\cdot\|$} denotes the norm associated with the
noise-weighted inner product. We then use Brent's
method to find the amplitude for which
\begin{equation}
    \rho_{\rm res}^{n_{\rm PN}}(A)=20 .
\end{equation}
In the absence of noise, this corresponds to
a difference in log-likelihood of 200 between the injected
waveform and the best-fitting base waveform. This criterion
is independent of the augmentation and remapping methods,
providing a common measure of the detectability of the
injected deviations that accounts for their degeneracies
with the binary parameters.

The resulting injection parameters are summarized in
Table~\ref{tab:toy_injections}. Although all injections
yield the same residual SNR, their fractional deviations
and accumulated dephasings differ by several orders of
magnitude. These differences illustrate the interplay between the
frequency dependence of the deviations, the sensitivity
of the instrument and the degeneracies with the binary
parameters. Negative-PN-order deviations primarily
accumulate at low frequencies, where LISA is less
sensitive. Moreover, once the phase difference becomes
large and varies rapidly with frequency, its contribution
to the residual SNR is essentially determined by the
signal power in that frequency interval, rather than by
the magnitude of the accumulated dephasing. Consequently,
a large low-frequency dephasing need not produce a larger
residual SNR than a much smaller deviation occurring in
a more sensitive part of the frequency band.

\begin{table}[!t]
    \caption{Injected power-law deviations defined by
    Eq.~\eqref{eq:powerlawmodel}. Both binaries have
    $q=2/3$, $\chi_1=0.9$, $\chi_2=0.8$ and  $\rm SNR=700$.
    For each injection, the
    amplitude is chosen such that the residual SNR after fitting with the base waveform is 20.
    $q_{\max}$ is the maximum absolute value
    of $q(f)$ over the frequency interval spanned by the
    spline knots, and
    $\Delta\phi=\int f\,\delta\Psi''(f)\,\mathrm{d}f$
    is the accumulated GW dephasing over
    the analysis band.}
    \label{tab:toy_injections}
    \begin{ruledtabular}
    \begin{tabular}{lcccc}
        $M$ [$M_\odot$] & PN order & $A$ & $q_{\max}$
        & $\Delta\phi$ [rad] \\
        \hline
        $5\times10^{6}$ & $-4$
            & $2.24\times10^{-5}$ & $0.83$ & $3112$ \\
        & $-1$
            & $0.015$ & $0.21$ & $231$ \\
        & $2$
            & $10.9$ & $0.23$ & $33.9$ \\
        \hline
        $5\times10^{5}$ & $-4$
            & $9.49\times10^{-10}$ & $0.016$ & $2809$ \\
        & $-1$
            & $1.08\times10^{-4}$ & $0.0069$ & $359$ \\
        & $2$
            & $0.571$ & $0.012$ & $6.1$ \\
    \end{tabular}
    \end{ruledtabular}
\end{table}

We analyze these injections using the waveform augmentation
and remapping methods described in
Secs.~\ref{sec:envelope} and \ref{sec:remapping}, respectively. Since we use the averaged LISA sensitivity
curve rather than explicitly computing the instrumental
response, the noise-weighted inner product reduces to a single frequency
integral instead of a sum over data channels.
For this proof-of-concept study, we flexibly parametrize the
untapered fractional phase-curvature deviation $q(f)$
using the spline prescription of Sec.~\ref{sec:spline},
and remap it to a deviation of the form
\begin{equation}
   \mathcal{A}_{\rm piv}
    \left(\frac{f}{f_{\rm piv}}\right)^{2n_{\rm PN}/3}\,.
\end{equation}
This ensures that both the
injected deviations and their flexible reconstructions
are subject to the same taper. The pivot frequency, $f_{
\rm piv}$ is computed as the median of the positions of the knots.
All the remapped posteriors of this section are obtained with the
median-based remapping of Sec.~\ref{sec:remap_goodness}, by sampling
Eq.~\eqref{eq:remap_posterior} in
$(\mathcal{A}_{\rm piv},n_{\rm PN},\sigma)$ and marginalizing over
$\sigma$.

For each binary system, we perform six injection-recovery analyses, recovering each of the three injected deviations using waveforms augmented with flexible phase-curvature corrections parametrized by 6 and 11 spline knots, respectively (corresponding to 5 and 10 comparison points in the remapping).
For practical purposes of accelerating convergence, the analyses with 11 knots are
initialized using posterior samples from the corresponding analyses with 6 knots.

\begin{figure}[t]
    \centering
    \includegraphics[width=0.8\linewidth]{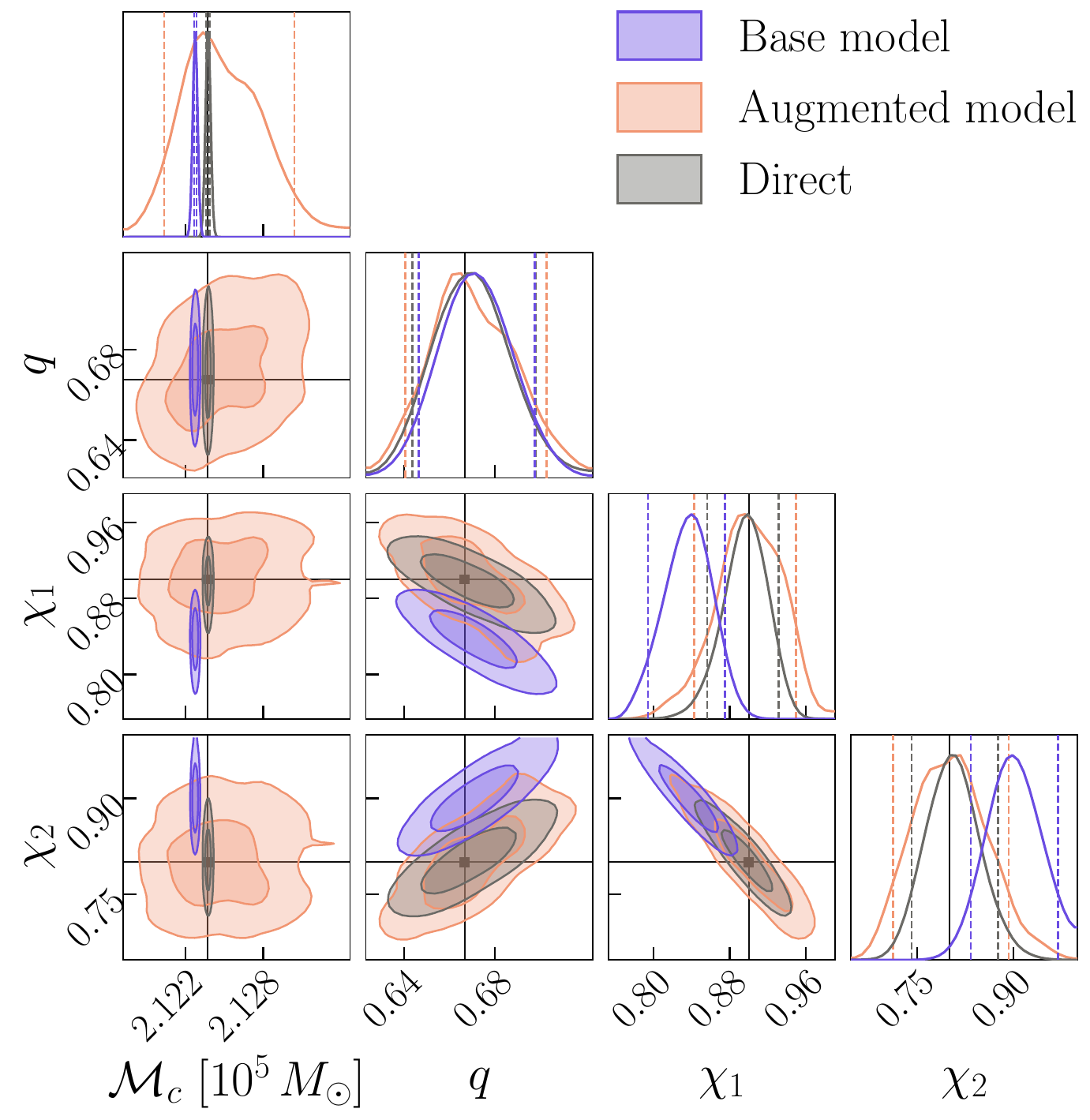}
    \caption{Marginal posteriors on the source parameters for the $-4$PN
    injection on the lighter binary ($M=5\times 10^{5}\,M_{\odot}$) of Table~\ref{tab:toy_injections}, recovered
    with the base waveform alone (Base model), with the base waveform augmented by an 11-knots flexible correction to the phase curvature (Augmented model),
    and with the parametrized power-law model (Direct). Filled contours show the 50\% and 90\% credible regions, dashed lines the 90\% credible intervals and black lines the injected values.
    }
    \label{fig:toybiascorner}
\end{figure}

\begin{figure}[t]
    \centering
    \includegraphics[width=0.95\linewidth]{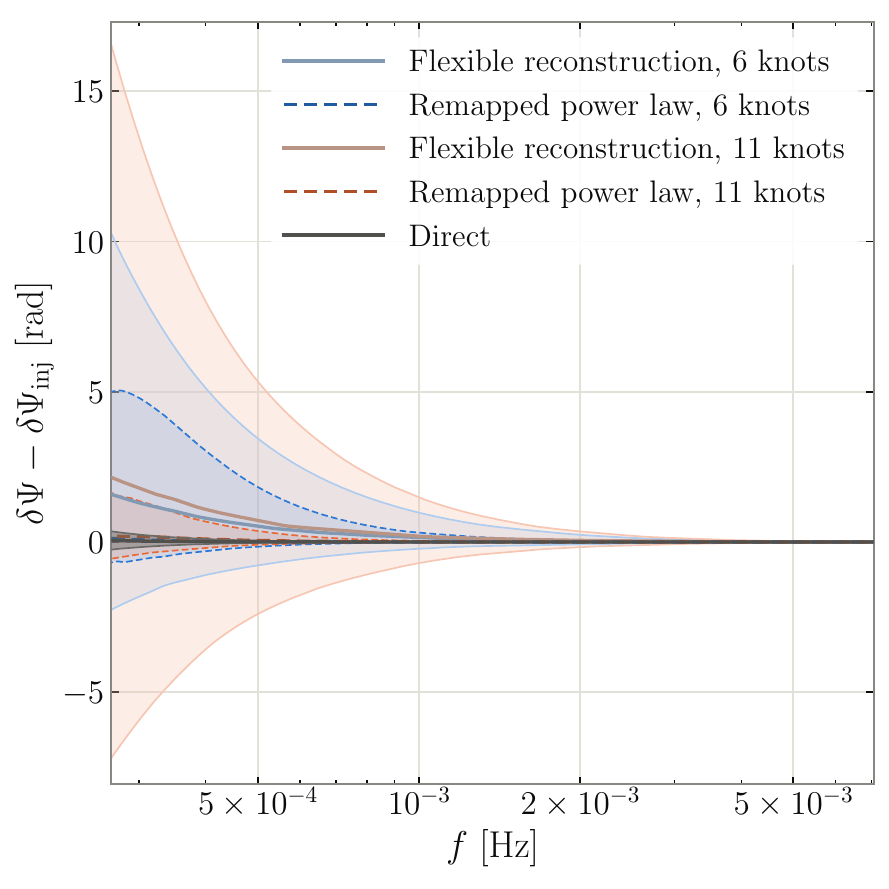}
    \caption{Difference between the reconstructed and injected phase deviations,
    $\delta\Psi-\delta\Psi_{\rm inj}$, for the $-4$PN injection
    on the lighter binary of Table~\ref{tab:toy_injections}.
    Results are shown for the flexible reconstructions using 6 and 11 knots
    (corresponding to 5 and 10 comparison points, respectively), their
    remapping onto the power-law model, and the direct inference.
    Lines indicate the medians and shaded regions represent
    the 90\% credible intervals at each frequency.
    }
    \label{fig:toyphasecomparison}
\end{figure}

\subsection{Results}
We begin by illustrating how augmenting the waveforms can mitigate biases in
the inferred source parameters. Figure~\ref{fig:toybiascorner} shows that, when
recovering a signal containing a $-4$PN deviation using the base waveform
alone, the posteriors on the mass and spin parameters are biased. In contrast,
the flexible augmentation is able to absorb the deviation, yielding estimates
of the source parameters consistent with their injected values. The resulting
posteriors are slightly broader than those obtained by directly fitting the
parametrized model used to generate the deviation, which serves as our benchmark
for the recovery. In particular we observe a degeneracy between the spline model coefficients and the chirp mass.

The corresponding reconstruction of the phase deviation is shown in Fig.~\ref{fig:toyphasecomparison}. Increasing the number of spline knots
naturally broadens the credible intervals of the flexible reconstruction.
Nevertheless, the phase deviations obtained after remapping are similar for
the two resolutions considered. In both cases, the remapped credible intervals
are broader than those obtained through direct inference and encompass them
over the entire frequency range.

\begin{figure*}
    \centering
    \includegraphics[width=0.8\linewidth]{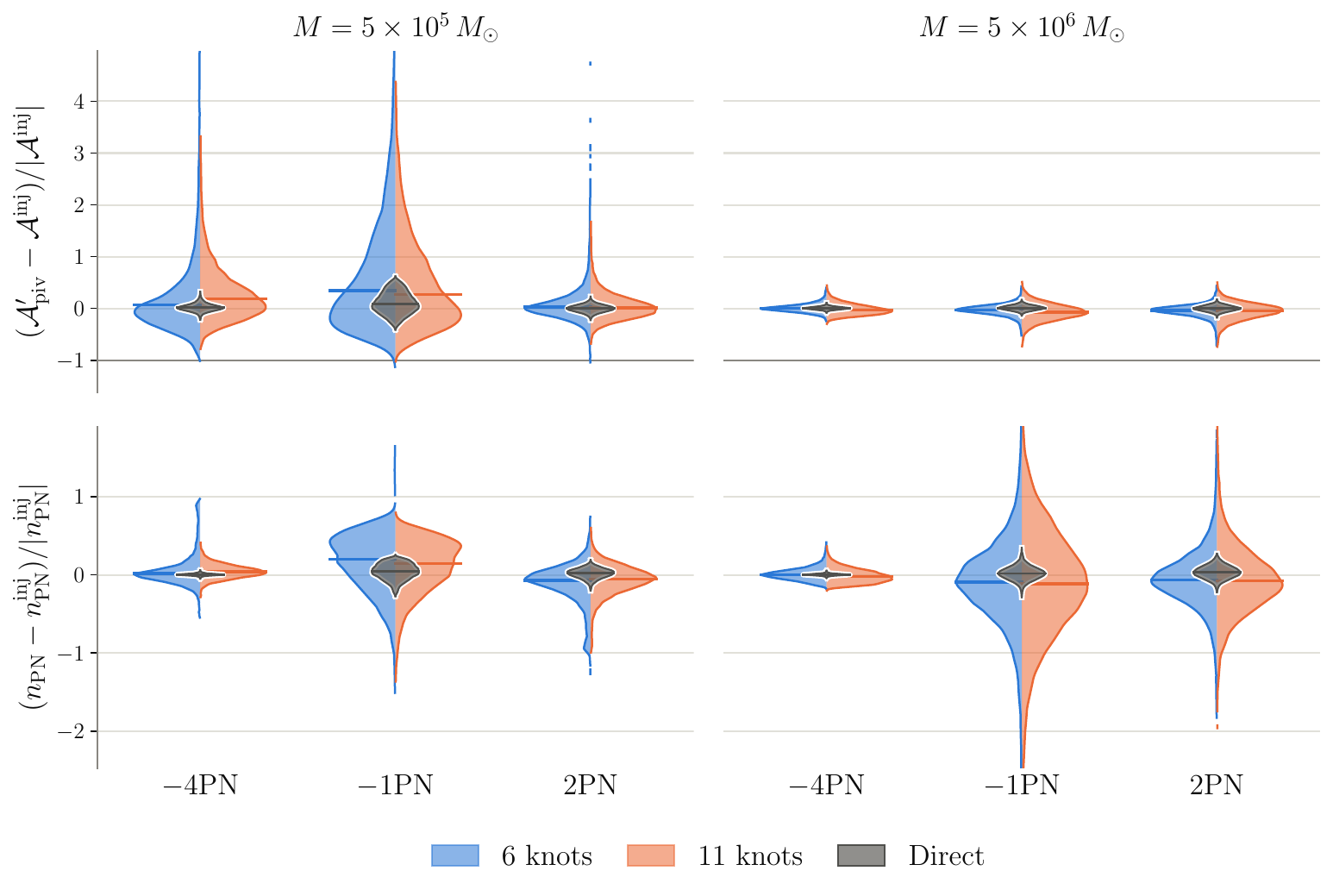}
    \caption{Remapped marginal posteriors on the power-law parameters
    $\mathcal{A}'_{\rm piv}$ and $n_{\rm PN}$ for the different injected PN orders, binary masses
    and resolutions of the flexible reconstruction. For each  binary, the amplitude is evaluated at a common pivot frequency $f_{\rm piv}'$, defined as the geometric mean of the pivot frequencies of its six remapping runs: $1.58\,{\rm mHz}$ for the lighter binary and $0.446\,{\rm mHz}$ for the heavier one.
    }
    \label{fig:pncomparisontoy}
\end{figure*}

We now assess the performance of our approach across the broader set of systems considered in this simplified setting.
Figure~\ref{fig:pncomparisontoy} shows the results of the remapping onto the power-law model, together with the posteriors obtained by directly fitting this model to the data. In all cases, the remapped posteriors are broader than those obtained through direct inference. This is expected, as the
two-step procedure generally entails a loss of information, depending on the accuracy of the flexible reconstruction and the number of comparison points used in the remapping. The two approaches are expected to converge in the limit where the SNR is sufficiently high for the flexible reconstruction to accurately capture the deviations present in the data,
and the number of informative comparison points tends to infinity. Under the conditions discussed in App.~\ref{app:median_remap}, the median-based remapping then recovers the Gaussian likelihood of the direct analysis. Nevertheless, in all cases considered here, the injected values of the power-law parameters lie within the 90\% marginal credible intervals of the remapped posteriors, demonstrating that the flexible reconstruction retains the information necessary for its subsequent interpretation in terms of the target model. The relative widths of the posteriors are of similar order across binary masses and PN orders, since our choice of amplitudes ensures that all injected deviations have the same residual SNR.

 Increasing the number of spline knots, and consequently
the number of comparison points, has two competing effects on the
remapped posteriors. On the one hand, increasing the flexibility of the
reconstruction can weaken the constraints on the deviation, as illustrated
in Fig.~\ref{fig:toyphasecomparison}. On the other hand, increasing the
number of comparison points allows the remapping to better discriminate
between different frequency dependencies of the target model and brings
the median-based remapping closer to a Gaussian likelihood. Depending on
which of these effects dominates, the remapped posteriors can either
narrow or broaden. In principle, one could retain the lower-resolution flexible reconstruction
while introducing a larger number of comparison points. However, departing from the frequency grid inferred in the flexible analysis would risk
assigning excessive weight to regions where the reconstruction is
dominated by the prior, potentially compromising the remapping. Our prescription instead allows the resolution of the comparison grid to adapt to the information provided by the data. Moreover, artificially increasing the number of comparison points without introducing additional degrees of freedom in the flexible reconstruction is not expected to improve the remapping, as the relevant quantity is the effective number of degrees of freedom of the model fitted in the first stage. This is discussed further in App.~\ref{app:effective_dimension}.

This study, in a simplified setting, validates our two-step approach to identifying and
interpreting deviations in GW signals. Although the
remapped posteriors are generally broader than those obtained through
direct inference, the remapping takes only a few minutes, compared to
several hours for a full Bayesian analysis. This computational advantage
allows us to efficiently explore different physical interpretations of a
deviation without repeating the full analysis for each target model.
A direct analysis is then only needed for the models that the
remapping singles out, if their full posterior is required.

\section{Application to LISA massive black-hole binaries}
\label{sec:lisa}

\begin{figure*}[!t]
\centering
\includegraphics[height=0.4\textwidth]{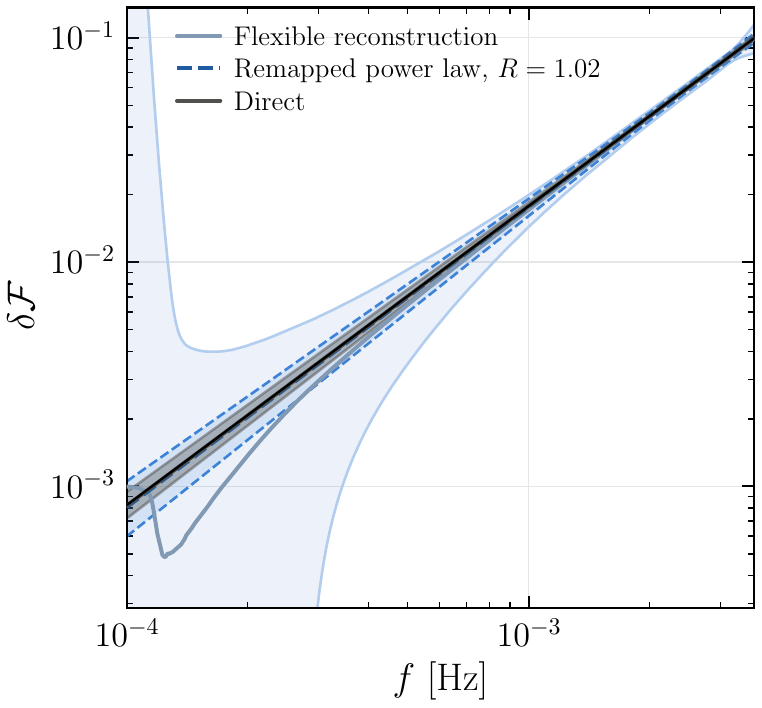}\hspace{0.04\textwidth}\includegraphics[height=0.4\textwidth]{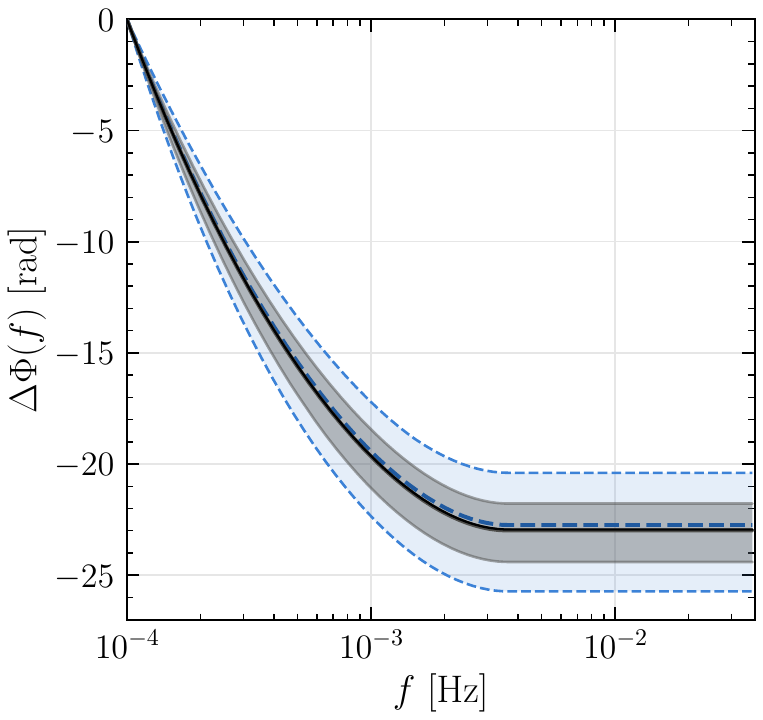}
\caption{Recovery of an injected $2$PN flux correction with $A=4.6$ in
Eq.~\eqref{eq:powerlawmodel} on the $q=2/3$ binary. \emph{Left:} flux deviation $\delta\mathcal{F}$ from
the flexible reconstruction, the direct analysis and the remapping, each with one
power law with index $n_{\rm PN}$ free, against the injection. \emph{Right:} dephasing
accumulated for the direct and remapped power laws. The remapped curves are evaluated at the median masses of the flexible posterior. Shaded regions show the 90\% credible intervals. }
\label{fig:lisa_quad}
\end{figure*}

We now consider
more realistic mock LISA data of massive black-hole binaries. Compared to the
simplified setting of Sec.~\ref{sec:toy}, we
include the full LISA response~\cite{Marsat:2020rtl}
instead of a sky-averaged sensitivity, so that the ecliptic longitude and
latitude of the source, $\lambda_{\rm ecl}$ and $\beta_{\rm ecl}$, its
inclination $\iota$ and the polarization angle $\psi$ are inferred together
with the other binary parameters (eleven in total). We also include the
higher harmonics of PhenomHM~\cite{London:2017bcn}, with
$(\ell,m)=(2,2),(2,1),(3,3),(3,2),(4,4)$ and $(4,3)$, and introduce the
deviation through the flux-based augmentation of Sec.~\ref{sec:flux}, which
modifies the phase and the amplitude of every harmonic self-consistently
through Eq.~\eqref{eq:fdot_lm}. The merger and ringdown are also included in
the data, although the flux-based augmentation does not modify them.

We inject all signals with a detector-frame total mass $M=10^6\,M_\odot$,
inclination $\iota=\pi/3$, polarization $\psi=\pi/6$, reference phase
$\phi_{\rm ref}=1.2$, and ecliptic longitude and latitude
$\lambda_{\rm ecl}=1.293$ and $\beta_{\rm ecl}=-0.303$. The mass ratio and
spins are varied and given in each section, to test the robustness of the
method to different choices.
For each injection, the luminosity
distance is set so that the total SNR is 700. We explore three
deviations of increasing complexity. These are a single power law, as in the
simplified setting (Sec.~\ref{sec:lisa_single}), the sum of two power laws
entering at different PN
orders (Sec.~\ref{sec:lisa_twopl}), and a power law modulated by localized
features (Sec.~\ref{sec:lisa_bumps}). Instead of fixing their detectability, as
in the simplified setting, we choose their form from physical considerations and their
amplitude for illustration. In any case, their detectability is similar. Fitting
the injected signals with the base waveform alone leaves a residual SNR between 12 and 55.

As in the simplified setting, the number of knots sets both the resolution of the
flexible reconstruction and the number of comparison points of the remapping.
We therefore start our analysis with six knots (five free knots and one cutoff knot) and assess whether these are sufficient to resolve the waveform deviation. Also as in Sec.~\ref{sec:toy}, all the remapped results of this section are obtained with the median-based remapping of Sec.~\ref{sec:remap_goodness}. The comparison observable is now the flux deviation, $O=\delta\mathcal{F}$. 

\subsection{A single power law}
\label{sec:lisa_single}

We start with power laws of the form of Eq.~\eqref{eq:powerlawmodel} in the
flux-based augmentation. On a binary with $q=2/3$, $\chi_1=0.9$ and $\chi_2=0.8$,
we inject a single power law with $n_{\rm PN}=2$ and
$A=4.6$, a relative $2$PN deviation of the type produced by a spin-induced
quadrupole moment different from that of a Kerr black hole. Although we choose
this amplitude for illustration, deviations of this size or larger would arise
if massive black holes were replaced by rotating boson stars, which have been
proposed as alternatives to supermassive black holes~\cite{Vaglio:2022flq, Cardoso:2019rvt}.
Our results for the flux and the corresponding phase are shown in
Fig.~\ref{fig:lisa_quad}. Both the flexible reconstruction and the direct
analysis with the power-law model follow the injected deviation and recover the
binary parameters. As in the simplified setting, the reconstruction is two to three times
broader than the direct analysis.

\begin{figure}[!t]
\centering
\includegraphics[width=0.9\columnwidth]{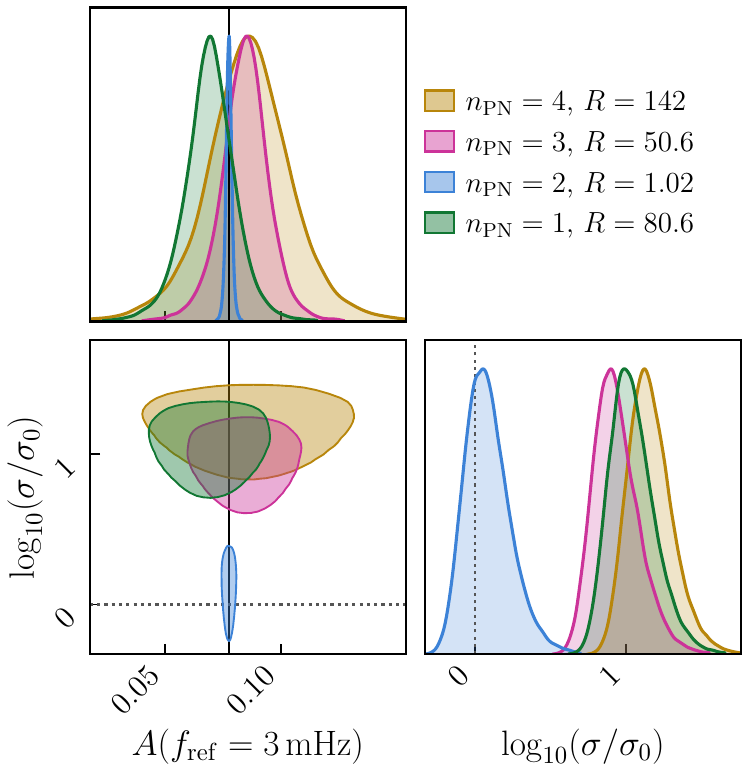}
\caption{Remapping of the flexible reconstruction of Fig.~\ref{fig:lisa_quad}
onto power laws with fixed index $n_{\rm PN}$ between $1$ and $4$.
Contours show the 90\% credible regions. }
\label{fig:lisa_quad_scan}
\end{figure}

Following the parametrized tests of GR performed in Refs.~\cite{LIGOScientific:2026fcf,LIGOScientific:2026oim}, in which the
deviation is allowed at one PN order at a
time, we first remap the
flexible reconstruction onto power laws with fixed $n_{\rm PN}$, from $1$ to $4$.
Each of these would normally require a separate analysis of the data.
The resulting posteriors are shown in Fig.~\ref{fig:lisa_quad_scan}.
Every fixed index gives an amplitude away from zero, so each single-order test
would detect the deviation, as is known for deviations that do not have the
assumed form~\cite{Meidam:2017dgf}. However, the different indices can be discriminated using the posterior distributions of the tolerance, $\sigma$, which favor much smaller values for the injected index than for all other indices, peaking at $\sigma\sim\sigma_0$, with $\sigma_0$ the reference tolerance defined below Eq.~\eqref{eq:selfcal}, as expected for a good reconstruction with the median-based remapping. The goodness of fit can be captured by the statistic $R$. We obtain $R\approx1.02$ for the injected index, compared to $R=51$--$142$ for the other indices, demonstrating the ability of this statistic to identify the correct frequency dependence of the deviation. Treating $n_{\rm PN}$ as a free parameter, as in the simplified setting, we obtain $n_{\rm PN}=2.01^{+0.18}_{-0.16}$ from the remapping, compared to $n_{\rm PN}=2.00^{+0.08}_{-0.08}$ from the direct analysis. As in previous examples, the remapping yields broader posteriors but accurately recovers the injected value. We obtain qualitatively similar results for deviations injected at other PN orders.

\subsection{Two power laws}
\label{sec:lisa_twopl}

We now consider deviations that are not confined to a single PN order. A massive
black-hole binary embedded in gas is subject to environmental effects, and its
signal may also carry a deviation from GR, so that the two act together at
different PN orders. When analyzed with a template for a single deviation, the
environmental effect can then be mistaken for a violation of GR~\cite{Garg:2024qxq}. Moreover, a given
modified theory of gravity generally changes several PN coefficients, whereas the
LVK tests consider each of them in isolation~\cite{LIGOScientific:2026oim}.

To see whether our method can separate the two, we inject the sum of two power
laws of opposite sign. The first has $n_{{\rm PN},1}=-4$ and $A_1=-10^{-8}$, a $-4$PN
term with $\delta\mathcal{F}<0$ that slows the inspiral, as for a binary that
gains angular momentum from its circumbinary disk~\cite{Garg:2024oeu}. The second
has $n_{{\rm PN},2}=-1$ and $A_2=4.16\times10^{-4}$, a $-1$PN term with
$\delta\mathcal{F}>0$, as produced by dipolar radiation, an additional channel of
energy loss that appears in many modified theories of gravity, like some scalar-tensor theories~\cite{Yagi:2011xp, Barausse:2016eii, Sotiriou:2013qea}. The
gas term dominates at low frequencies and the dipolar term above $0.32\,$mHz,
where the total deviation changes sign. We inject this deviation on a more
asymmetric binary, with $q=0.4$, $\chi_1=0.7$ and $\chi_2=0.5$, at $18.0\,$Gpc. At fixed total mass, a smaller mass
ratio makes the inspiral longer. The signal then enters the band about $200$ days before
merger, against $180$ days for $q=2/3$, which gives the two terms more cycles to
act on. It also tests the robustness of the method to the choice of source.

\begin{figure}[!t]
\centering
\includegraphics[width=\columnwidth]{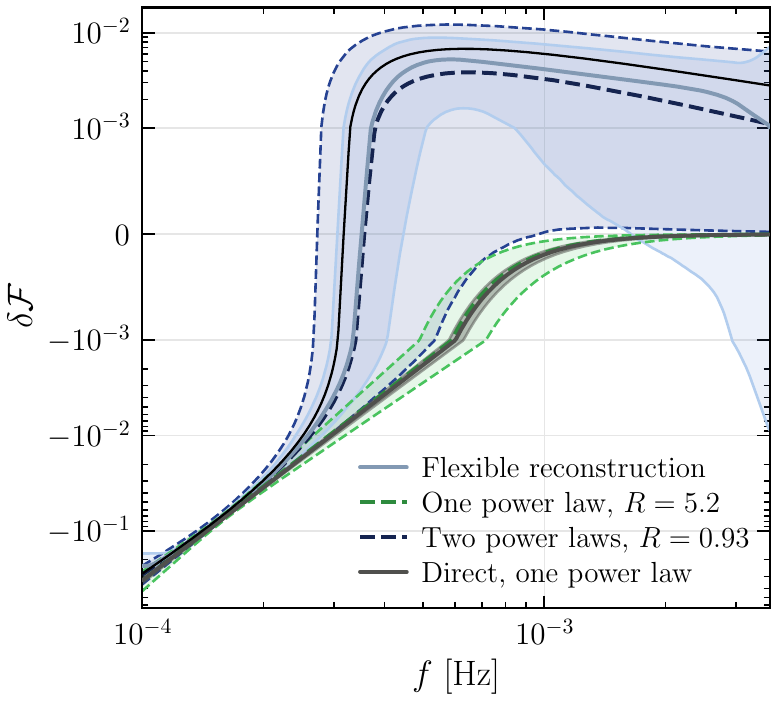}
\caption{Recovery of the sum of two power-law corrections to the flux, a $-4$PN term ($n_{{\rm PN},1}=-4$) and a $-1$PN term ($n_{{\rm PN},2}=-1$) in
Eq.~\eqref{eq:powerlawmodel}, injected on the $q=0.4$ binary. The flux deviation $\delta\mathcal{F}$ is shown on a
symmetric logarithmic axis, linear within $\pm10^{-3}$. Shaded regions show the 90\% credible intervals. }
\label{fig:lisa_twopl}
\end{figure}

The reconstructed flux deviation is shown in Fig.~\ref{fig:lisa_twopl}. As for a single power
law, the flexible reconstruction follows the injected deviation, including its
change of sign, and recovers the binary parameters. A direct analysis
with a single power law, by contrast, is as biased as when using the base waveform alone, and
finds $n_{\rm PN}=-4.85^{+0.20}_{-0.18}$. It misses the positive dipolar term at high
frequencies and leaves a residual SNR of $7.3$, against $2.0$ for the flexible
reconstruction and $12.2$ for the base waveform alone.

\begin{figure}[!t]
\centering
\includegraphics[width=0.975\columnwidth]{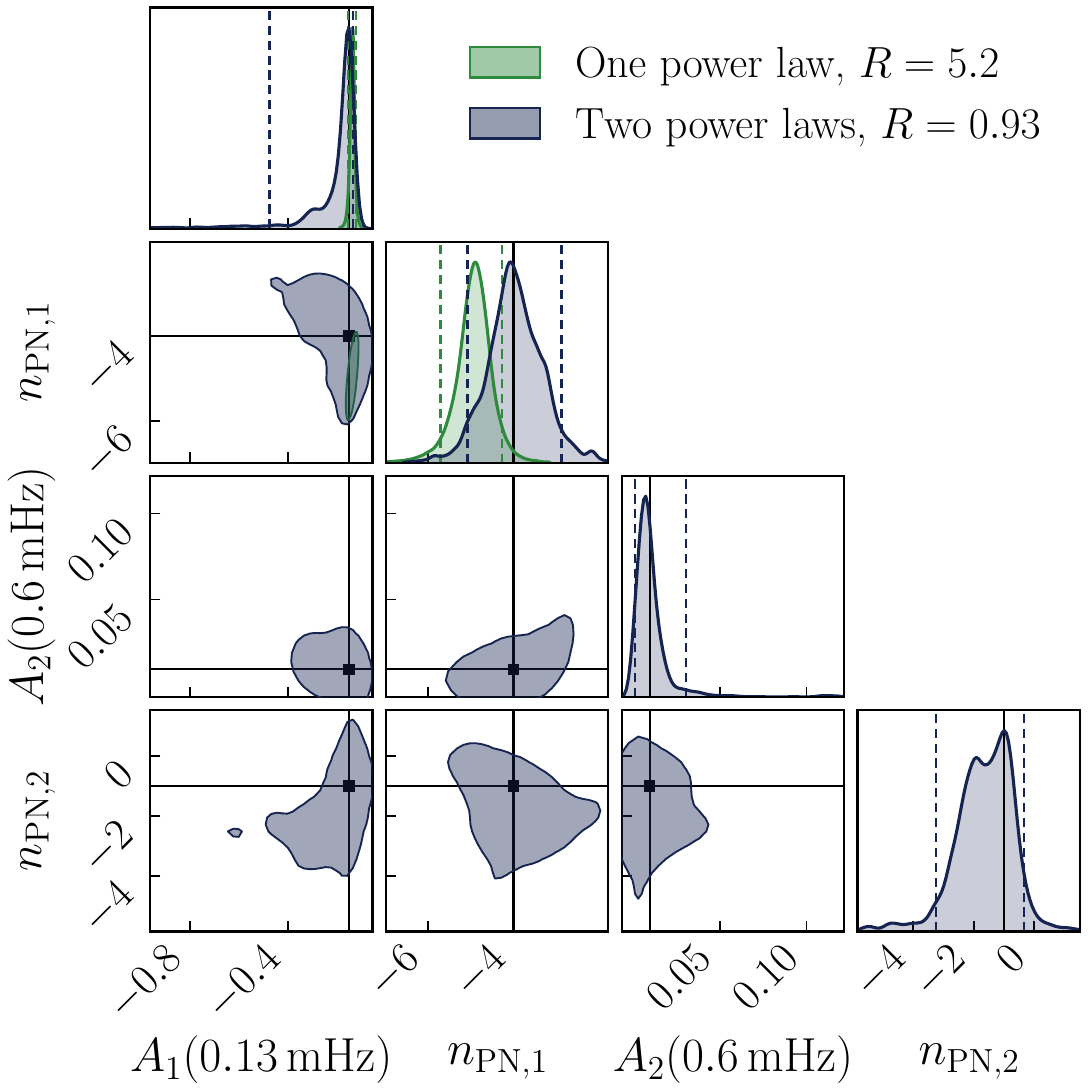}
\caption{Posteriors of the remapping of the flexible reconstruction of
Fig.~\ref{fig:lisa_twopl} onto one and two power laws, with their
goodness-of-fit statistic $R$. The tail
toward large negative $A_1$ comes from the
near-degeneracy of two laws with similar indices, whose amplitudes can then grow
with opposite signs. Contours show the 90\% credible regions. }
\label{fig:lisa_twopl_corner}
\end{figure}

Figure~\ref{fig:lisa_twopl_corner} shows the posteriors obtained by remapping the
flexible reconstruction onto one and two power laws.
Remapping onto a single power law gives $R=5.2$,
above the value of approximately unity expected for an adequate model, with $n_{\rm PN}=-4.91^{+0.82}_{-1.07}$. Whereas assessing the adequacy of the target model through direct inference requires additional diagnostics or comparisons with alternative models, $R$ provides such a diagnostic directly from the flexible reconstruction. Remapping the same
reconstruction onto two power laws gives $R=0.93$, with
$n_{{\rm PN},1}=-4.0^{+1.4}_{-1.3}$ and $n_{{\rm PN},2}=-1.6^{+1.5}_{-2.6}$, both consistent with
the injected values.  The second index is less precise, as expected for
a term of about one percent of the flux constrained by only five comparison
points. As a goodness-of-fit statistic, $R$ therefore singles out the correct model using the same flexible reconstruction and provides a general measure of the adequacy of the target model, with values close to unity indicating good agreement given the precision of the reconstruction.

\subsection{Localized features}
\label{sec:lisa_bumps}

Finally, we consider a torque with features localized in frequency, which no
combination of a few power laws describes. These could arise for massive
black-hole binaries in circumbinary disks~\cite{Lai:2022ylu}. Stochastic variability in the gas flow~\cite{Garg:2026xgp},
due for instance to turbulence, makes the torque that the gas exerts on the binary
oscillate significantly about its mean, which is usually computed for a laminar
flow. As the binary sweeps through the band, oscillations much faster than the
inspiral average out over many cycles, whereas those with a correlation time
comparable to the time the binary takes to cross a given frequency range appear
as localized bumps in the flux about the mean power law.

We model these by perturbing the $n_{\rm PN}=-4$ term of
Sec.~\ref{sec:lisa_twopl}, with $A=-10^{-8}$, with two Gaussian bumps
in $\log f$,
\begin{equation}
  \delta\mathcal{F}(f)\!=\!A\,(\pi Mf)^{-8/3}\!\left\{1\!+\!\sum_{j=1}^{2}a_j
  \exp\!\left[-\frac{\log_{10}^2(f/f_j)}{2w^2}\right]\right\} .
  \label{eq:bumps}
\end{equation}
We take a $50\%$ enhancement of the torque at $f_1=0.15\,$mHz, $a_1=0.5$,
followed by a $50\%$ suppression at $f_2=0.3\,$mHz, $a_2=-0.5$, both with
$w=0.1$. The bumps are thus above half their height between $0.11$ and
$0.20\,$mHz and between $0.23$ and $0.39\,$mHz, respectively, and the binary
takes about three months to cross the first and two weeks to cross the second. We
inject this deviation on the binary of Sec.~\ref{sec:lisa_single}, with $q=2/3$. In this case, we perform the flexible reconstruction with eight knots (seven free knots and one cutoff knot), two more than for the power-law deviations, as six knots were insufficient to resolve both features. In most draws, two knots fall between $0.12$ and $0.4\,$mHz, close to the enhancement and on the suppression. Without prior
knowledge of the features, the number of knots could instead be increased until
the reconstruction no longer changes, or sampled together with their positions
using reversible-jump MCMC, as discussed in Sec.~\ref{sec:discussion}.

\begin{figure}[!t]
\centering
\includegraphics[width=\columnwidth]{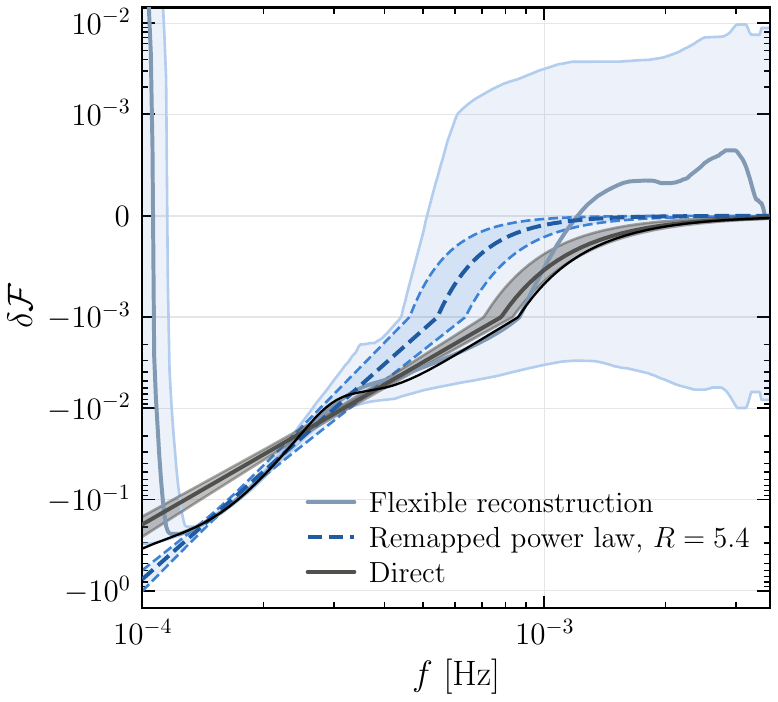}
\caption{Same as Fig.~\ref{fig:lisa_twopl}, for an injected $-4$PN flux correction perturbed by two
bumps, Eq.~\eqref{eq:bumps}.}
\label{fig:lisa_bumps}
\end{figure}

Our results are illustrated in Fig.~\ref{fig:lisa_bumps}. The flexible
reconstruction resolves both features, between about $0.12$ and $0.4\,$mHz.
Above about $0.5\,$mHz, the deviation is too small to be resolved, and the
reconstruction follows its prior. We verified that recovering the signal with the base waveform alone leads to large biases, shifting the chirp mass by $13\sigma$. By contrast, a
direct analysis with a single power law is unbiased. It recovers the
chirp mass within $1\sigma$ and an index consistent with the underlying one,
$n_{\rm PN}=-3.81^{+0.22}_{-0.47}$. The power law captures the mean torque~\cite{Copparoni:2025jhq}, as found for
stochastic torques in hydrodynamical simulations, but it cannot follow the
localized features, which remain in the residual. The direct analysis leaves a
residual SNR of $9.2$, against $2.4$ for the flexible reconstruction and $15.0$
for the base waveform alone.

Remapping the flexible reconstruction onto a single power law gives $R=5.4$, again
above the value of approximately unity expected for an adequate model. As in the previous section, $R$
flags the inadequacy of the model from the flexible reconstruction alone, whereas the
direct analysis shows no sign of it in its parameters, only in its residual. The
remapped index, $n_{\rm PN}=-5.9^{+0.9}_{-1.2}$, also disagrees with the one obtained through direct inference. The direct analysis compares waveforms and averages over the
features, whereas the remapping compares the flux deviation itself, weighted by
how precisely the reconstruction measures it. That precision is highest between
the enhancement and the suppression, where the deviation falls from $1.5$ to
$0.5$ times the baseline value. A single power law fitted there must fall faster
than the underlying one, explaining the steeper remapped index.

\section{Conclusion}
\label{sec:discussion}

Detecting a deviation from a model and interpreting it are distinct
problems. Detection needs only minimal assumptions on the form of the
deviation, whereas interpretation needs a model for each candidate
effect. Separating the two allows the data to be characterized once
and then confronted with any number of models. 
Population studies of CBs have moved toward this
separation. Non-parametric models reconstruct the distributions of
masses and spins with minimal assumptions on their
form~\cite{Edelman:2022ydv, Callister:2023tgi, Rinaldi:2021bhm} and are used alongside parametric models in the population analyses of
the LVK Collaboration~\cite{LIGOScientific:2026ctl}. The agnostic reconstructions
can then be mapped onto parametric or astrophysically informed models
without refitting the data~\cite{Fabbri:2025faf,Rinaldi:2025evs,Blanchet:2026ike}. In this work, we apply, for the first time, the same approach for waveform deviations arising from 
beyond-GR physics and astrophysical environmental effects. We first augment our base waveform
models with flexible deviations inferred directly from the data and
then remap the reconstructed deviations onto specific target models.
The data are analyzed only once, and any model, including future
ones, can be confronted with the same reconstruction.

We discuss two distinct approaches to the flexible
augmentation of waveform models. In the first, we introduce
flexible modifications to the energy flux and propagate them
consistently to the waveform amplitude and phase through the
stationary-phase approximation. This limits the number of additional free parameters introduced in
the analysis but is restricted to the inspiral regime. In the
second approach, amplitude and phase deviations are parametrized
independently of one another. Such deviations can be introduced
separately for each waveform harmonic or through a common
modification shared across harmonics. Since our investigation
of this approach is restricted to the dominant $(2,2)$ harmonic,
these two prescriptions are equivalent in the examples
considered here. Furthermore, we restrict ourselves to phase
modifications in this second approach. A more comprehensive
investigation of these different prescriptions, including
amplitude modifications and higher harmonics, is left to
future work.

We apply our framework to mock LISA observations, first considering an idealized setup in which the detector response is accounted for through the sky-averaged sensitivity curve. Within this setup, we systematically assess the ability of our approach to mitigate biases in the inferred source properties and to recover deviations entering at different PN orders across binary systems with different properties. We then perform a more realistic analysis of selected systems, explicitly accounting for the LISA response. In both cases, we find that the proposed two-step procedure successfully recovers the properties of the deviations injected into the data. The remapped posteriors coincide with those obtained through direct inference only in the limits discussed in App.~\ref{app:gaussian_limit} and are generally broader, but their credible intervals consistently encompass the injected parameter values. Our framework also provides a measure of how well different target models reproduce the reconstructed deviation, without requiring a dedicated Bayesian analysis for each of them. With each remapping taking only a few minutes, compared to several hours for a full Bayesian analysis, our approach can therefore guide the selection of the most promising models for subsequent direct inference to obtain tighter constraints. 

We also demonstrate that our approach successfully reconstructs deviations with a frequency dependence more complex than that of a simple power law, highlighting its potential for richer tests of GR and searches of environmental effects. Although in this work we have primarily considered inspiral modifications, the independent parametrization of amplitude and phase deviations is not  restricted to this regime and could be extended to probe deviations during the merger and ringdown. This is particularly relevant for mitigating waveform modeling inaccuracies in the strong-field relativistic regime, which have been shown to induce significant systematic biases in the analysis of high-SNR observations~\cite{Toubiana:2023cwr,Dhani2024Systematics,Capuano2025Ringdown}.

Several choices enter the implementation of our framework,
including the parametrization of the flexible deviations,
the definition of the remapping kernel, and the priors on
the spline-knot coordinates and number of knots. Here, we
have presented the prescriptions that yielded the most
satisfactory reconstructions in our investigations and
explored the impact of some of these choices. Of particular
interest is the number of spline knots, which we have kept
fixed in individual analyses while investigating the impact
of varying it. Increasing the number of knots generally
improves the accuracy of the remapping, not necessarily
because the flexible reconstruction itself becomes more
accurate, but because a larger number of comparison
points contributes to the remapping. As discussed above,
defining the comparison points from the inferred knot
locations is a desirable feature of our framework: it allows
the remapping to adapt to the regions of the frequency
domain that are most informative about the deviation,
rather than assigning excessive weight to regions where
the reconstruction is predominantly prior-driven.

In principle, the number of knots could itself be treated
as a free parameter by exploiting the reversible-jump
capabilities of the \texttt{Eryn}
sampler~\cite{Karnesis:2023ras}. This, however, raises an
important question concerning the prior on the complexity
of the flexible reconstruction. Current waveform models
are not sufficiently accurate for all the high-SNR signals
expected to be observed by LISA and next-generation
ground-based detectors, potentially leading to significant
biases in the inferred source
parameters~\cite{Toubiana:2023cwr,Kapil2024Systematics,
Dhani2024Systematics}. Nevertheless, the improvement in
the likelihood afforded by additional deviation parameters
may not always be sufficient to overcome the Occam penalty
associated with their introduction, even when these
additional parameters substantially mitigate systematic
biases. Consequently, the model favored by Bayesian
evidence need not be the one that yields the least biased
parameter estimates. An important avenue for future research
will therefore be to establish physically motivated priors
on the number of the additional
degrees of freedom through systematic injection--recovery
studies using high-accuracy base waveforms, like numerical-relativity simulations.

Our framework is general and can be applied to different types of CBs, including those observed by LVK and future ground-based detectors. For extreme mass-ratio inspirals, whose adiabatic waveforms are driven by the fluxes, the flux-based approach could probe environmental and beyond-GR effects without assuming their functional form. Another interesting application would be the study of stochastic GW backgrounds, where flexible deviations from a base spectrum could be reconstructed and subsequently remapped onto astrophysical or cosmological models.

Finally, flexible waveform augmentations could absorb inaccuracies and missing physical effects in the waveform models used to analyze overlapping signals, thereby mitigating biases and signal leakage across reconstructed sources. In this context, a natural extension of our approach would be to remap the full waveforms onto alternative waveform models, rather than remapping only the deviations. Although this would likely reduce the computational gains of the method, it would enable the exploration of waveform models that differ substantially from the base waveform model used in the flexible reconstruction. We leave the investigation of the performance of our framework in the presence of overlapping signals and its integration into the LISA Global Fit to future work.

\begin{acknowledgments}

\noindent  We thank Emma Balzanelli for valuable discussions that helped us understand the impact of the number of comparison points and Alessandro Santini for initial discussions on the project. R.M.S. thanks CNPq (141351/2023-3) and CAPES (88881.127569/2025-01) for financial support. A.T. and D.G are supported by 
ERC Starting Grant No.~945155--GWmining, MUR Young Researchers Grant No. SOE2024-0000125, Cariplo Foundation Grant No.~2021-0555, 
Italian-French University (UIF/UFI) Grant No.~2025-C3-386,
MUR Grant ``Progetto Dipartimenti di Eccellenza 2023-2027'' (BiCoQ),
and the INFN TEONGRAV initiative. The work of F.D. is supported by the European Research Council (ERC) Advanced Grant \textit{De Tenebris} (grant agreement No. 101198798), funded by the European Union. JG acknowl-
edges support from the Simons Foundation International via Grant
No. SFI-MPS- BH-00012593-06.
\end{acknowledgments}

\appendix

\section{Gaussian remapping}\label{app:gaussian_limit}

In this appendix, we show how the tolerance $\sigma$ quantifies the agreement between the flexible reconstruction and the target model, under which conditions the remapping becomes exact, and why averaging over a finite number of posterior draws makes this limit difficult to reach. We then establish the conditions under which the median-based remapping recovers the same likelihood. Finally, we show how increasing the number of comparison points at fixed dimensionality of the flexible reconstruction can lead to artificially narrow posteriors and discuss how to prevent this. We use the notation of Sec.~\ref{sec:remap_goodness}.

\subsection{Correct limit of the remapping}\label{app:mean_remap}

In terms of the precision $\beta=1/\sigma^2$, the Gaussian
conversion kernel of Eq.~\eqref{eq:kernel} reads
\begin{equation}
    K_i(\lambda,\beta)
    =\frac{\beta^{n/2}}{\sqrt{\det(2\pi C_i)}}\,
    e^{-\beta Q_i/2}.
    \label{eq:app_gaussian_kernel}
\end{equation}
At fixed target parameters and for $Q_i>0$, it is maximized at
\begin{equation}
    \hat\beta_i=\frac{n}{Q_i},
    \qquad
    \hat\sigma_i^2=\frac{Q_i}{n},
    \label{eq:app_gaussian_precision}
\end{equation}
where $\hat\sigma_i^2$ is the mean squared whitened residual.
The best-fit tolerance is thus the misfit in units of the uncertainty
of the reconstruction, accounting for the correlations between the
compared values, and approaches zero when the target model reproduces
the draw exactly. Within the approximation of
Eq.~\eqref{eq:median_likelihood_approx}, the median-based
remapping behaves in the same way, with $Q_i$ replaced by
the weighted median $\tilde Q$.
Unlike for a single draw, however, $\tilde Q$ does not generally
vanish for an adequate target model, since no prediction can approach
all the draws at once. The best-fit tolerance then reflects the
intrinsic scatter of the reconstruction, which constitutes the
reference of the goodness-of-fit statistic $R$ of
Eq.~\eqref{eq:selfcal}.

The kernel also narrows as the number of informative comparison
points grows. Up to a constant, its logarithm is
\begin{equation}
    \ln K_i=-\frac{n}{2}
    \left(\beta\hat\sigma_i^2-\ln\beta\right).
\end{equation}
If the expression in parentheses approaches a smooth function of
$(\lambda,\beta)$ with nonvanishing curvature around
its minimum, the kernel becomes approximately Gaussian in these
parameters, with a covariance proportional to $1/n$.
As $n$ increases, it therefore concentrates on the target parameters
that best reproduce the reconstruction.

This assumes that the kernel has a maximum at a finite tolerance,
$\hat\sigma_i>0$. If the target model reproduces the draw exactly,
$Q_i=0$, the kernel instead keeps growing as $\sigma\rightarrow0$,
and there is no maximum to approximate. In the limit
$\sigma\rightarrow0$, for a fixed comparison grid and a
positive-definite $C_i$, the kernel becomes a delta function in
the compared values,
\begin{align}
    &\lim_{\sigma\rightarrow0}
    p(\bar O_i|\bar B_i,\theta_{\gamma,i},
    \lambda,\theta_\lambda,\xi)
   =\delta^{(n)}
    \left[\bar O_i-\hat O(\bar B_i,\theta_\lambda,\lambda)\right],
    \label{eq:app_gaussian_delta}
\end{align}
so the target model must reproduce the reconstruction exactly at
every comparison point. If the comparison points are dense enough
to identify the deviation, and the flexible model can represent
the target model, this agreement extends over the whole frequency
range. If, in addition, the binary parameters and the induced
priors are treated consistently, and the comparison observable
retains the information that distinguishes the waveforms, the
remapped likelihood of Eq.~\eqref{eq:remap_likelihood} recovers
the likelihood of a direct analysis with the target model in the
limit of infinitely many posterior draws and vanishing tolerance.

\subsection{Median-based remapping}\label{app:median_remap}

In practice, approaching this limit with a finite number of posterior
draws is difficult, since only draws that lie very close to the
target-model prediction contribute appreciably to the remapping.
Marginalizing Eq.~\eqref{eq:app_gaussian_kernel} over $\beta$ with
an unbounded log-uniform prior yields
\begin{equation}
    \int_0^\infty\frac{{\rm d}\beta}{\beta}\,
    \beta^{n/2}\,e^{-\beta Q_i/2}
    =\Gamma\!\left(\frac{n}{2}\right)
    \left(\frac{Q_i}{2}\right)^{-n/2},
    \label{eq:app_beta_marginal}
\end{equation}
so that the estimator of Eq.~\eqref{eq:mc_estimator_delta} becomes,
up to additional finite factors,
$\sum_i\omega_i|r_i|^{-n}$, where $r_i=L_i^{-1}\Delta_i$ is the
whitened residual. If the target-model prediction lies within the reconstruction, such that the reweighted residual density $p(r)$ is continuous and nonzero at $r=0$, the probability of sampling a residual with norm smaller than $\epsilon$ is
\begin{equation}
    P(|r|<\epsilon)\simeq p(0)V_n\epsilon^n,
\end{equation}
for small $\epsilon$, where $V_n$ is the volume of the unit
$n$-ball. The probability of obtaining a contribution
$|r|^{-n}$ larger than $x$ is therefore, for large $x$,
\begin{equation}
    P(|r|^{-n}>x)
    =P(|r|<x^{-1/n})
    \simeq\frac{p(0)V_n}{x}.
\end{equation}
Thus, the expectation
of $|r|^{-n}$ diverges logarithmically.
For $N_s$ independent draws from the reweighted distribution,
the largest sampled contribution typically scales as $N_s$.
Integrating the probability tail up to this scale explains
why the empirical average typically grows as $p(0)V_n\ln N_s$
rather than converging to a finite value.
Although a finite lower bound on $\sigma$ regularizes this
divergence, the estimator can still be dominated by a few
exceptionally close draws when very small tolerances are allowed.
This motivates the median-based remapping of
Eq.~\eqref{eq:median_likelihood}, whose tolerance is determined
by the typical agreement between the flexible reconstruction
and the target model rather than by rare posterior draws.

We now compare the two remapping prescriptions in the Gaussian
limit. Throughout the following derivation, expectations and
medians are taken with respect to the distribution of posterior
draws reweighted by $\omega_i$, thereby accounting for the induced prior on the compared observables. For simplicity, we consider a
common covariance $C$ and assume that the whitened residuals $r_i$
of the reweighted draws follow a multivariate Gaussian distribution
with unit covariance and mean $m(\lambda)$
\begin{equation}
    m(\lambda)=\mathbb{E}_{\omega}[r_i(\lambda)]
    =L^{-1}\mathbb{E}_{\omega}[\Delta_i(\lambda)],
\end{equation}
where $L$ is the Cholesky factor of the covariance matrix
$C=LL^{\rm T}$. The Gaussian approximation is expected to hold at sufficiently high SNR, when the posterior
is approximately Gaussian and the induced prior on the value of the flexible function at the points used for remapping is sufficiently broad and varies slowly over the region supported by the posterior.

Under these assumptions, the squared Mahalanobis distance of each
draw follows a noncentral $\chi^2$ distribution,
\begin{equation}
    Q_i(\lambda)=|r_i|^2
    \sim\chi^2_n(\zeta(\lambda)),
    \qquad
    \zeta(\lambda)=|m(\lambda)|^2,
\end{equation}
where the noncentrality parameter $\zeta(\lambda)$ quantifies
the squared distance between the mean of the reweighted
reconstruction and the target-model prediction in whitened
coordinates.
In the following, we omit the dependence of $\zeta$ on $\lambda$
for brevity.

The expectation of the Gaussian conversion kernel can be
computed analytically using the moment-generating function of
the noncentral $\chi^2$ distribution,
\begin{equation}
    \mathbb{E}\left[e^{tQ}\right]
    =(1-2t)^{-n/2}
    \exp\left(\frac{\zeta t}{1-2t}\right),
    \qquad t<\frac{1}{2}.
\end{equation}
Taking $t=-1/(2\sigma^2)$, we obtain
\begin{equation}
    \mathbb{E}[K_i]
    =
    \frac{(1+\sigma^2)^{-n/2}}{\sqrt{\det(2\pi C)}}
    \exp\left[-\frac{\zeta}{2(1+\sigma^2)}\right].
    \label{eq:app_mean_kernel}
\end{equation}
Thus, in the limit $\sigma\rightarrow0$,
\begin{equation}
    \mathbb{E}[K_i]
    \longrightarrow
    \frac{1}{\sqrt{\det(2\pi C)}}e^{-\zeta/2}, \label{eq:limit_mean}
\end{equation}
recovering the Gaussian density evaluated at the target-model
prediction, as anticipated from Eq.~\eqref{eq:app_gaussian_delta}.
However, the relative variance of the individual conversion
kernels, which can be computed using the same moment-generating
function, scales as $\sigma^{-n}$ as $\sigma\rightarrow0$.
Consequently, the number of posterior draws required to estimate
their expectation accurately increases rapidly as the tolerance
decreases, particularly when the number of comparison points is
large.

In contrast, the median-based function is determined by the
weighted median $\tilde Q(\lambda)$ of the squared Mahalanobis
distances. If the induced prior is sufficiently broad and
approximately constant over the region supported by the posterior,
the prior weights $\omega_i$ are approximately constant.
Under the Gaussian approximation introduced above and for a
sufficiently large number of posterior draws, we can therefore
approximate the weighted median as
\begin{equation}
    \tilde Q(\lambda)\simeq M_n(\zeta(\lambda)),
    \label{eq:app_median_definition}
\end{equation}
where $M_n(\zeta)$ denotes the median of a noncentral $\chi^2$
distribution with $n$ degrees of freedom and noncentrality
parameter $\zeta$. More generally, this equality holds in the
limit $N_s\rightarrow\infty$ whenever the distribution of the
reweighted whitened residuals is Gaussian with unit covariance,
even if the induced prior is not locally flat. Since the exponential is monotonic in $Q_i$, for a
common covariance the median-based prescription is equivalent
to taking the weighted median of the individual conversion kernels.
Under the Gaussian approximation, the median-based function
therefore reads
\begin{equation}
    \mathcal{L}_{\rm remap}(\zeta,\sigma)
    \propto
    \sigma^{-n}
    \exp\left[-\frac{M_n(\zeta)}{2\sigma^2}\right].
\end{equation}
Maximizing the two remapping functions with respect to $\sigma$
at fixed $\zeta$ yields
\begin{align}
    \hat\sigma_{\rm mean}^2
    &=\max\left(0,\frac{\zeta}{n}-1\right),\\
    \hat\sigma_{\rm med}^2
    &=\frac{M_n(\zeta)}{n}.
    \label{eq:app_optimal_tolerances}
\end{align}
In particular, when the target model reproduces the mean of the
reconstruction ($\zeta=0$), the arithmetic mean favors
a vanishing tolerance, whereas the median-based remapping favors
a finite tolerance set by the intrinsic scatter of the reconstruction,
$\hat\sigma_{\rm med}^2=M_n(0)/n\simeq1$.
The median-based prescription thus avoids the small-tolerance
regime in which estimating the arithmetic mean becomes
numerically challenging.

The mean and variance of $Q_i$ are $n+\zeta$ and
$2(n+2\zeta)$, respectively. For a large number of comparison
points and fixed $\zeta$, the central limit theorem implies
that the distribution of $Q_i$ approaches a Gaussian
distribution. Its median therefore becomes close to its
mean relative to its standard deviation, motivating the
approximation $M_n(\zeta)\simeq n+\zeta$.

Marginalizing over $\sigma$ with an unbounded log-uniform prior,
as in Eq.~\eqref{eq:app_beta_marginal}, we obtain
\begin{equation}
    \mathcal{L}_{\rm remap}(\zeta)
    \propto M_n(\zeta)^{-n/2}.
    \label{eq:app_marginal_median}
\end{equation}
This expression also approximates the marginalized remapping
function for sufficiently broad, bounded log-uniform priors.
Using the large-$n$ approximation for the median gives
\begin{equation}
    \frac{\mathcal{L}_{\rm remap}(\zeta)}
    {\mathcal{L}_{\rm remap}(0)}
    \simeq
    \left(1+\frac{\zeta}{n}\right)^{-n/2},
\end{equation}
suggesting that, as $n$ increases, the median-based remapping
recovers the same Gaussian likelihood as the arithmetic mean
of Eq.~\eqref{eq:app_mean_kernel} in the limit of vanishing
tolerance.

We can establish this result more rigorously and characterize
the behavior of the median-based remapping for finite $n$.
The median $M_n(\zeta)$ is defined implicitly by
\begin{equation}
    F_{n,\zeta}(M_n(\zeta))=\frac{1}{2},
\end{equation}
where $F_{n,\zeta}$ is the cumulative distribution function of
the noncentral $\chi^2$ distribution.
The latter can be expressed as a Poisson mixture of central
$\chi^2$ distributions,
\begin{align}
    F_{n,\zeta}(x)
    &=\sum_{k=0}^{\infty}W_k(\zeta)F_{n+2k,0}(x),\\
    W_k(\zeta)&=e^{-\zeta/2}\frac{(\zeta/2)^k}{k!}.
    \label{eq:app_poisson_mixture}
\end{align}
Differentiating with respect to $\zeta$ and using
${\rm d}W_k/{\rm d}\zeta=(W_{k-1}-W_k)/2$, with $W_{-1}=0$,
we obtain
\begin{align}
    \frac{\partial F_{n,\zeta}(x)}{\partial\zeta}
    =\frac{1}{2}\sum_{k=0}^{\infty}W_k(\zeta)
    \big[&F_{n+2k+2,0}(x)
    \nonumber\\
    &-F_{n+2k,0}(x)\big].
\end{align}
Using the recurrence relation for central $\chi^2$
distributions,
\begin{equation}
    F_{\nu+2,0}(x)-F_{\nu,0}(x)
    =-2f_{\nu+2,0}(x),
\end{equation}
where $f_{\nu,0}$ denotes the corresponding probability
density, we obtain
\begin{align}
    \frac{\partial F_{n,\zeta}(x)}{\partial\zeta}
    &=-\sum_{k=0}^{\infty}W_k(\zeta)
    f_{n+2k+2,0}(x)
   =-f_{n+2,\zeta}(x).
\end{align}
Implicit differentiation of the equation defining the median
then gives
\begin{equation}
    \frac{{\rm d}M_n(\zeta)}{{\rm d}\zeta}
    =
    \frac{f_{n+2,\zeta}(M_n(\zeta))}
    {f_{n,\zeta}(M_n(\zeta))}.
    \label{eq:app_median_derivative}
\end{equation}
At $\zeta=0$, the distribution reduces to a central $\chi^2$
distribution, for which
\begin{equation}
    \frac{f_{n+2,0}(x)}{f_{n,0}(x)}=\frac{x}{n}.
\end{equation}
Hence,
\begin{equation}
    M_n(\zeta)=M_n(0)
    \left[1+\frac{\zeta}{n}+\mathcal{O}(\zeta^2)\right].
\end{equation}
Substituting into Eq.~\eqref{eq:app_marginal_median}, we obtain
\begin{equation}
    \ln\frac{\mathcal{L}_{\rm remap}(\zeta)}
    {\mathcal{L}_{\rm remap}(0)}
    =-\frac{\zeta}{2}+\mathcal{O}(\zeta^2).
    \label{eq:app_robust_local_limit}
\end{equation}
Thus, even for a finite number of comparison points, the
median-based remapping recovers the leading-order dependence
of the Gaussian likelihood for target-model predictions close
to the mean of the reconstruction.

More generally, using the Poisson-mixture representation
of Eq.~\eqref{eq:app_poisson_mixture},
Eq.~\eqref{eq:app_median_derivative} can be expressed as
\begin{equation}
    \frac{{\rm d}\ln M_n(\zeta)}{{\rm d}\zeta}
    =
    \frac{
    \displaystyle\sum_{k=0}^{\infty}
    \frac{W_k(\zeta)}{n+2k}f_{n+2k,0}(M_n(\zeta))
    }{
    \displaystyle\sum_{k=0}^{\infty}
    W_k(\zeta)f_{n+2k,0}(M_n(\zeta))
    }.
\end{equation}
The right-hand side is a weighted average of $1/(n+2k)$
with nonnegative weights, and therefore
\begin{equation}
    -\frac{1}{2}
    \leq
    \frac{{\rm d}\ln\mathcal{L}_{\rm remap}}{{\rm d}\zeta}
    <0.
\end{equation}
The median-based remapping thus has the same maximum as the
Gaussian likelihood but decreases more slowly away from it,
\begin{equation}
    \frac{\mathcal{L}_{\rm remap}(\zeta)}
    {\mathcal{L}_{\rm remap}(0)}
    \geq e^{-\zeta/2}.
\end{equation}
For large $\zeta$ and fixed $n$, $M_n(\zeta)\simeq\zeta$,
so the median-based likelihood decays as a power law rather
than exponentially.

As $n\rightarrow\infty$ at fixed $\zeta$, $M_n(\zeta)/n$
approaches unity, and for every fixed $k$,
\begin{equation}
    \frac{f_{n+2k,0}(M_n(\zeta))}
    {f_{n,0}(M_n(\zeta))}
    =
    \prod_{j=0}^{k-1}\frac{M_n(\zeta)}{n+2j}
    \longrightarrow1.
\end{equation}
The Poisson weights suppress contributions from large $k$,
so the logarithmic derivative of the median-based likelihood
approaches $-1/2$. Integrating over $\zeta$, we recover
\begin{equation}
    \frac{\mathcal{L}_{\rm remap}(\zeta)}
    {\mathcal{L}_{\rm remap}(0)}
    \xrightarrow{\;n\rightarrow\infty\;}
    e^{-\zeta/2}.
    \label{eq:app_robust_limit}
\end{equation}
The two remapping prescriptions therefore recover the same
Gaussian likelihood through different mechanisms: averaging
the conversion kernels recovers it in the limit of vanishing
tolerance, whereas the median-based remapping recovers it
locally for any $n$ and converges to it at fixed $\zeta$ as the
number of comparison points increases. Importantly, the latter
prescription achieves this without requiring the tolerance to
vanish.

Finally, under the same Gaussian assumptions and for sufficiently
large $N_s$, $Q_0\simeq M_n(0)$, and the goodness-of-fit statistic
of Eq.~\eqref{eq:selfcal} becomes
\begin{equation}
    R=\frac{\tilde Q(\hat\lambda)}{Q_0}
    \simeq\frac{M_n(\zeta(\hat\lambda))}{M_n(0)}
    \simeq1+\frac{\zeta(\hat\lambda)}{n},
\end{equation}
where the last expression holds to leading order in
$\zeta(\hat\lambda)$. Thus, $R$ is close to unity when the target
model reproduces the mean of the reconstruction and increases
as the discrepancy between the two grows.

\subsection{Effective number of independent comparison points}
\label{app:effective_dimension}

Let us consider a reconstructed observable $O(x;\gamma)$
that depends on $p$ parameters, $\gamma$, and is evaluated
at $n$ comparison points $x_1,\ldots,x_n$. We assume that
the parameters are sufficiently well constrained for their
reweighted posterior distribution to be approximated by a
multivariate Gaussian with mean $\bar\gamma$ and covariance
$\Sigma_\gamma$.

In this limit, we can expand the reconstructed observable
around $\bar\gamma$,
\begin{equation}
    \bar O(\gamma_i)
    \simeq
    \bar O(\bar\gamma)
    + J(\gamma_i-\bar\gamma),
\end{equation}
where $J$ is the $n\times p$ Jacobian matrix with elements
\begin{equation}
    J_{ka} =
    \left.
    \frac{\partial O(x_k;\gamma)}
    {\partial \gamma_a}
    \right|_{\gamma=\bar\gamma}.
\end{equation}
To leading order, the covariance matrix of the reconstructed
observable is therefore
\begin{equation}
    C \simeq J\Sigma_\gamma J^{\rm T}.
\end{equation}
Provided that the comparison points are chosen such that $J$
has full column rank, the leading-order covariance matrix has
rank $p$ for any $n\geq p$. Thus, although the observable is
evaluated at $n$ comparison points, its fluctuations are, to
leading order, confined to a $p$-dimensional subspace.

Consider now remapping the reconstructed observable onto
the same model, parametrized by $\lambda$.
For values of $\lambda$ sufficiently close to $\bar\gamma$,
we similarly have
\begin{equation}
    \Delta_i(\lambda)
    \simeq J(\gamma_i-\lambda).
\end{equation}
Using the pseudoinverse of the leading-order covariance matrix,
the squared Mahalanobis distance becomes
\begin{align}
    Q_i(\lambda)
    &= \Delta_i^{\rm T}C^+\Delta_i 
    \simeq
    (\gamma_i-\lambda)^{\rm T}
    \Sigma_\gamma^{-1}
    (\gamma_i-\lambda).
\end{align}
Consequently, in this limit, $Q_i(\lambda)$ follows a
noncentral $\chi^2$ distribution with $p$, rather than $n$,
degrees of freedom,
\begin{equation}
    Q_i(\lambda)\sim\chi_p^2(\zeta(\lambda)),
\end{equation}
where the noncentrality parameter introduced in
App.~\ref{app:median_remap} now reads
\begin{equation}
    \zeta(\lambda) =
    (\bar\gamma-\lambda)^{\rm T}
    \Sigma_\gamma^{-1}
    (\bar\gamma-\lambda).
\end{equation}
The distribution of the misfit is therefore independent of
the number of comparison points once all $p$ independent
directions of variation of the reconstructed observable
are captured.

This redundancy affects the mean- and median-based estimators
differently. For the mean-based estimator, retaining the
$\sigma^{-n}$ dependence of the original conversion kernel
and following the derivation of Eq.~\eqref{eq:app_mean_kernel},
we obtain
\begin{equation}
    \mathbb{E}[K_i]
    \propto
    \frac{\sigma^{p-n}}{(1+\sigma^2)^{p/2}}
    \exp\left[-\frac{\zeta}{2(1+\sigma^2)}\right].
\end{equation}
Although the additional factor $\sigma^{p-n}$ affects the
dependence of the remapping likelihood on $\sigma$, it is
independent of $\lambda$. Hence, in the limit
$\sigma\rightarrow0$, we still recover the relative Gaussian
likelihood of Eq.~\eqref{eq:limit_mean} for $\lambda$, irrespective of the number of comparison points.

The situation is different for the median-based estimator,
for which the inferred tolerance remains finite. In this
case, the median of the misfit is given by $M_p(\zeta)$.
Marginalizing over $\sigma$ with a sufficiently broad
log-uniform prior, as in Eq.~\eqref{eq:app_marginal_median},
we obtain
\begin{equation}
    \ln\frac{\mathcal{L}_{\rm remap}(\zeta)}
    {\mathcal{L}_{\rm remap}(0)}
    = -\frac{n}{2}
    \ln\left[\frac{M_p(\zeta)}{M_p(0)}\right].
\end{equation}
Using the expansion of $M_p(\zeta)$ around $\zeta=0$
derived in App.~\ref{app:median_remap}, this yields
\begin{equation}
    \ln\frac{\mathcal{L}_{\rm remap}(\zeta)}
    {\mathcal{L}_{\rm remap}(0)}
    = -\frac{n}{2p}\zeta+\mathcal{O}(\zeta^2).
\end{equation}
Consequently, increasing the number of comparison points
beyond $p$ can artificially narrow the remapped posterior,
despite not introducing additional information about the
reconstructed observable.

This suggests modifying the median-based remapping function
of Eq.~\eqref{eq:median_likelihood} to account for the
effective number of independent degrees of freedom,
$n_{\rm eff}$, of the reconstructed observable,
\begin{equation}
    \mathcal{L}_{\rm remap}(\lambda,\sigma)
    \propto
    \sigma^{-n_{\rm eff}}
    \exp\left[-\frac{\tilde Q(\lambda)}{2\sigma^2}\right].
\end{equation}
In the example considered here, $n_{\rm eff}=p$, and this
modification recovers the local behavior of the Gaussian
likelihood independently of the number of comparison points.
In more general cases, the effective number of independent
degrees of freedom could be estimated from the covariance
structure of the reconstructed observable, although nonlinear
terms can introduce additional covariance eigenmodes beyond
those captured by the linear approximation considered here.

In the approach adopted in this work, the comparison points are determined by the knots of the flexible reconstruction, rather than by evaluating the reconstructed observable on an arbitrarily dense grid. The derivation above provides further motivation for this choice, as it avoids introducing redundant comparison points that could artificially narrow the median-based remapped posteriors.

\section{Remapping with the Student-$t$ distribution}
\label{app:student_remapping}
An alternative to the Gaussian conversion kernel of
Eq.~\eqref{eq:gaussianproc} is to use a Student-$t$
distribution. The motivation for introducing this
additional flexibility is to reduce the sensitivity of the
remapping to large discrepancies between the flexible
reconstruction and the target-model prediction at a
limited number of comparison points. Ideally, when the
target model accurately reproduces the flexible
reconstruction and the residuals are consistent with
Gaussian fluctuations, we would expect to recover the
Gaussian prescription.

To account for the covariance between the reconstructed
observables, we first whiten the residual $\Delta_i$ using
the Cholesky decomposition of $C_i$,
\begin{equation}
    C_i=L_iL_i^{\rm T} \label{eq:cholesky},
\end{equation}
and define
\begin{equation}
    r_i=L_i^{-1}\Delta_i,
    \label{eq:student_whitened_residual}
\end{equation}
such that
\begin{equation}
    Q_i=\sum_{k=1}^{n}r_{ik}^2.
\end{equation}
In terms of these whitened residuals, the Gaussian
conversion kernel corresponds to a product of independent
Gaussian densities with zero mean and variance $\sigma^2$,
together with the appropriate Jacobian determinant.
We replace each of these Gaussian densities with a
Student-$t$ density,
\begin{equation}
    p(r|\nu,\sigma)
    =
    \frac{F(\nu)}{\sigma}
    \left[
        1+\frac{r^2}{\nu\sigma^2}
    \right]^{-(\nu+1)/2},
\end{equation}
where
\begin{equation}
    F(\nu)
    =
    \frac{
        \Gamma\left(\frac{\nu+1}{2}\right)
    }{
        \Gamma\left(\frac{\nu}{2}\right)
        \sqrt{\pi\nu}
    },
\end{equation}
and $\nu$ and $\sigma$ are the number of degrees of
freedom and the scale parameter, respectively. For
$\nu>2$, the variance of the distribution is
\begin{equation}
    {\rm Var}(r)=\frac{\nu}{\nu-2}\sigma^2.
\end{equation}
The conversion kernel becomes
\begin{align}
    &K_i(\lambda,\theta_\lambda,\sigma,\nu)
   \!=\!
    \frac{1}{\sqrt{\det C_i}}
  \!  \left[\frac{F(\nu)}{\sigma}\right]^n
  \!  \prod_{k=1}^{n}
    \left[
        1\!+\!\frac{r_{ik}^2}{\nu\sigma^2}
    \right]^{-(\nu+1)/2}\!.
    \label{eq:student_kernel}
\end{align}
The auxiliary remapping parameters are now
$\xi=(\sigma,\nu)$.

\paragraph{Recovery of the Gaussian kernel.}

As in App.~\ref{app:mean_remap}, we introduce the
precision $\beta=1/\sigma^2$ and express the logarithm of
the conversion kernel as
\begin{align}
    \ln K_i
    &=
    -\frac{1}{2}\ln\det C_i
    +n\ln F(\nu)
    +\frac{n}{2}\ln\beta
    \nonumber\\
    &\quad-
    \frac{\nu+1}{2}
    \sum_{k=1}^{n}
    \ln\left[
        1+\frac{\beta r_{ik}^2}{\nu}
    \right].
    \label{eq:student_logkernel}
\end{align}
Let us first consider the case in which the target-model
prediction approaches the flexible reconstruction.
At fixed tolerance, as $r_{ik}\rightarrow0$ for all $k$,
the last term in Eq.~\eqref{eq:student_logkernel} vanishes
and the dependence of the conversion kernel on $\nu$ is
entirely determined by its normalization, $F(\nu)$.
For any finite $\nu>0$,
\begin{equation}
    F(\nu)<\frac{1}{\sqrt{2\pi}},
\end{equation}
while
\begin{equation}
    \lim_{\nu\rightarrow\infty}F(\nu)
    =\frac{1}{\sqrt{2\pi}}.
\end{equation}
The conversion kernel in the limit of vanishing
residuals and at fixed tolerance is therefore maximized
for $\nu\rightarrow\infty$.

More generally, in this limit we have
\begin{equation}
    \left[1+\frac{\beta r_{ik}^2}{\nu}\right]^{-(\nu+1)/2}
    \longrightarrow
    \exp\left[-\frac{\beta r_{ik}^2}{2}\right],
\end{equation}
and hence
\begin{equation}
    K_i\longrightarrow
    \frac{1}{\sqrt{\det C_i}}
    \left(\frac{\beta}{2\pi}\right)^{n/2}
    \exp\left[-\frac{\beta Q_i}{2}\right].
\end{equation}
We thus recover the Gaussian conversion kernel of
Eq.~\eqref{eq:gaussianproc}.

In practice, however, the tolerance $\sigma$ and the
number of degrees of freedom $\nu$ are inferred jointly.
The preference for finite or infinite $\nu$ is therefore
determined not by the absolute magnitude of the residuals,
but rather by their distribution relative to the inferred
tolerance. If the whitened residuals are consistent with
independent Gaussian fluctuations, the expected
logarithm of the conversion kernel is maximized in the
Gaussian limit. We therefore expect the additional
flexibility introduced by $\nu$ to be primarily relevant
when the distribution of residuals departs from this
assumption.

\paragraph{Impact of large residuals on the inferred
tolerance.}

To understand when the Student-$t$ prescription can lead
to different remapping results, we investigate the
relation between the residuals and the inferred tolerance.
Differentiating Eq.~\eqref{eq:student_logkernel} with
respect to $\beta$, we obtain
\begin{align}
    \frac{\partial\ln K_i}{\partial\beta}
    &=
    \frac{n}{2\beta}
    -
    \frac{\nu+1}{2}
    \sum_{k=1}^{n}
    \frac{r_{ik}^2}
    {\nu+\beta r_{ik}^2}.
\end{align}
The optimal precision $\hat\beta_i$ for fixed $\nu$ and
target-model parameters therefore satisfies
\begin{equation}
    \frac{1}{\hat\beta_i}
    =
    \frac{1}{n}
    \sum_{k=1}^{n}
    a_{ik}(\hat\beta_i,\nu)r_{ik}^2,
    \label{eq:student_wavg}
\end{equation}
where we have introduced the residual-dependent weights
\begin{equation}
    a_{ik}(\beta,\nu)
    =
    \frac{\nu+1}{\nu+\beta r_{ik}^2}.
    \label{eq:student_weights}
\end{equation}
Equivalently, in terms of the tolerance parameter,
\begin{equation}
    \hat\sigma_i^2
    =
    \frac{1}{n}
    \sum_{k=1}^{n}
    \frac{(\nu+1)r_{ik}^2}
    {\nu+r_{ik}^2/\hat\sigma_i^2}.
    \label{eq:student_optimal_scale}
\end{equation}
As in the Gaussian case, the optimal squared tolerance
is determined by the squared whitened residuals.
The crucial difference is that the residuals are now
weighted according to their magnitude relative to the
tolerance.

In particular, at fixed $\beta$ and $\nu$, the contribution
of an individual residual to Eq.~\eqref{eq:student_wavg}
saturates for large residuals,
\begin{equation}
    a_{ik}(\beta,\nu)r_{ik}^2
    \longrightarrow
    \frac{\nu+1}{\beta},
    \qquad
    \beta r_{ik}^2\gg\nu.
\end{equation}
This contrasts with the Gaussian kernel, for which the
contribution of each squared whitened residual grows
without bound. Consequently, a few large discrepancies
can substantially increase the inferred tolerance in the
Gaussian prescription, effectively reducing the
constraining power of all comparison points. The
Student-$t$ prescription can instead accommodate these
discrepancies through its heavier tails, while maintaining
a smaller tolerance for the bulk of the reconstruction.

We can make this argument more quantitative by rewriting
Eq.~\eqref{eq:student_wavg} as
\begin{equation}
    \frac{1}{\nu+1}
    =
    \frac{1}{n}
    \sum_{k=1}^{n}
    \frac{\hat\beta_i r_{ik}^2}
    {\nu+\hat\beta_i r_{ik}^2}.
    \label{eq:student_precision_condition}
\end{equation}
Since the function $x\mapsto x/(\nu+x)$ is concave for
$x\geq0$, Jensen's inequality yields
\begin{equation}
    \frac{1}{\nu+1}
    \leq
    \frac{\hat\beta_i q_i}
    {\nu+\hat\beta_i q_i},
\end{equation}
where $q_i=Q_i/n$ is the mean squared whitened residual.
Rearranging this expression, we obtain
\begin{equation}
    \hat\beta_i\geq\frac{1}{q_i}
    =\frac{n}{Q_i},
    \label{eq:student_precision_bound}
\end{equation}
or, equivalently,
\begin{equation}
    \hat\sigma_i^2\leq\frac{Q_i}{n}.
\end{equation}
Thus, whenever a finite optimal precision exists, the
Student-$t$ kernel yields a tolerance at most as large as
that obtained with the Gaussian kernel. Equality is
recovered when all squared whitened residuals are identical
or in the Gaussian limit $\nu\rightarrow\infty$.
The difference between the two prescriptions is therefore
related to the heterogeneity of the residuals, rather than
simply to their overall magnitude.

\paragraph{Implications for the remapping.}

An important property of the Gaussian conversion kernel
is that its optimal tolerance tends to zero as the
target-model prediction approaches the flexible
reconstruction. We now show that this property is
preserved by the Student-$t$ prescription.

If all whitened residuals are rescaled by a common
factor $\epsilon>0$,
\begin{equation}
    r_{ik}\rightarrow\epsilon r_{ik},
\end{equation}
Eq.~\eqref{eq:student_precision_condition} implies, at
fixed $\nu$,
\begin{equation}
    \hat\beta_i\rightarrow
    \frac{\hat\beta_i}{\epsilon^2},
    \qquad
    \hat\sigma_i\rightarrow\epsilon\hat\sigma_i.
\end{equation}
Consequently, as the discrepancy between the target-model
prediction and the flexible reconstruction vanishes, the
optimal tolerance tends to zero, as in the Gaussian case.
Moreover, the standardized residuals
$r_{ik}/\hat\sigma_i$ remain unchanged under this
rescaling. This illustrates why decreasing the overall
magnitude of the residuals alone does not necessarily
lead to a preference for $\nu\rightarrow\infty$ when
the tolerance is also inferred.

The Student-$t$ prescription can be particularly useful
when the target model reproduces the flexible
reconstruction well over most of the comparison domain,
but a few discrepancies arise, for instance, from local
inaccuracies of the flexible reconstruction. In this
case, the Gaussian prescription may yield an excessively
large tolerance, whereas the Student-$t$ prescription
can retain the constraining power of the regions where
the reconstruction and the target model agree.

This additional flexibility should, however, be
interpreted with care. Large residuals may also reflect
genuine inadequacies of the target model, rather than
inaccuracies of the flexible reconstruction. In this
case, downweighting them may lead to apparently tighter
constraints on the target-model parameters while masking
discrepancies that would otherwise provide evidence
against the model.

When the target model provides an accurate description
of the reconstructed observable and the remaining
discrepancies are consistent with Gaussian fluctuations,
we expect to recover the Gaussian prescription.
The Student-$t$ kernel should therefore be regarded as a
more flexible extension of the Gaussian kernel, rather
than as a prescription that necessarily improves the
remapping.

Finally, we note that, unlike the Gaussian kernel, the
product of independent Student-$t$ densities is not
invariant under orthogonal transformations of the
whitened residuals. Its definition therefore depends on
the choice of whitening transformation, which in this
work is specified by the Cholesky decomposition of $C_i$.

\bibliography{PRD}

@article{Blanchet:2026ike,
    author = "Blanchet, Emma and Schiebelbein-Zwack, Aryanna and Fishbach, Maya",
    title = "{Regression on Regression: Mapping Data-Driven Binary Black Hole Merger Rate Fits to Progenitor Histories}",
    eprint = "2606.02431",
    archivePrefix = "arXiv",
    primaryClass = "astro-ph.HE",
    month = "6",
    year = "2026"
}

@article{Kapil2024Systematics,
    author = "Kapil, Veome and Reali, Luca and Cotesta, Roberto and Berti, Emanuele",
    title = "{Systematic bias from waveform modeling for binary black hole populations in next-generation gravitational wave detectors}",
    journal = "Phys. Rev. D",
    volume = "109",
    number = "10",
    pages = "104043",
    year = "2024",
    doi = "10.1103/PhysRevD.109.104043",
    eprint = "2404.00090",
    archivePrefix = "arXiv",
    primaryClass = "gr-qc"
}

@article{Dhani2024Systematics,
    author = "Dhani, Arnab and V{\"o}lkel, Sebastian H. and Buonanno, Alessandra and Estelles, Hector and Gair, Jonathan and Pfeiffer, Harald P. and Pompili, Lorenzo and Toubiana, Alexandre",
    title = "{Systematic Biases in Estimating the Properties of Black Holes Due to Inaccurate Gravitational-Wave Models}",
    journal = "Phys. Rev. X",
    volume = "15",
    number = "3",
    pages = "031036",
    year = "2025",
    doi = "10.1103/5pks-qz6b",
    eprint = "2404.05811",
    archivePrefix = "arXiv",
    primaryClass = "gr-qc"
}

@article{Capuano2025Ringdown,
    author = "Capuano, Lodovico and Vaglio, Massimo and Chandramouli, Rohit S. and Pitte, Chantal L. and Kuntz, Adrien and Barausse, Enrico",
    title = "{Systematic bias in LISA ringdown analysis due to waveform inaccuracy}",
    journal = "Phys. Rev. D",
    volume = "112",
    number = "10",
    pages = "104031",
    year = "2025",
    doi = "10.1103/86yd-x1sl",
    eprint = "2506.21181",
    archivePrefix = "arXiv",
    primaryClass = "gr-qc"
}

@article{Toubiana:2023cwr,
    author = "Toubiana, Alexandre and Pompili, Lorenzo and Buonanno, Alessandra and Gair, Jonathan R. and Katz, Michael L.",
    title = "{Measuring source properties and quasinormal mode frequencies of heavy massive black-hole binaries with LISA}",
    eprint = "2307.15086",
    archivePrefix = "arXiv",
    primaryClass = "gr-qc",
    doi = "10.1103/PhysRevD.109.104019",
    journal = "Phys. Rev. D",
    volume = "109",
    number = "10",
    pages = "104019",
    year = "2024"
}

@article{Robson:2018ifk,
    author = "Robson, Travis and Cornish, Neil J. and Liu, Chang",
    title = "{The construction and use of LISA sensitivity curves}",
    eprint = "1803.01944",
    archivePrefix = "arXiv",
    primaryClass = "astro-ph.HE",
    doi = "10.1088/1361-6382/ab1101",
    journal = "Class. Quantum Grav.",
    volume = "36",
    number = "10",
    pages = "105011",
    year = "2019"
}

@article{Husa:2015iqa,
    author = {Husa, Sascha and others},
    title = {Frequency-domain gravitational waves from
             nonprecessing black-hole binaries.
             I. New numerical waveforms and anatomy of the signal},
    journal = {Phys. Rev. D},
    volume = {93},
    pages = {044006},
    year = {2016},
    doi = {10.1103/PhysRevD.93.044006},
    eprint = {1508.07250},
    archivePrefix = {arXiv},
    primaryClass = {gr-qc}
}

@incollection{Thorne1987,
  author    = {Thorne, Kip S.},
  title     = {Gravitational radiation},
  booktitle = {Three Hundred Years of Gravitation},
  editor    = {Hawking, S. W. and Israel, W.},
  publisher = {Cambridge University Press},
  address   = {Cambridge},
  year      = {1987},
  pages     = {330--458},
  isbn      = {978-0521343121}
}

@article{Karnesis:2023ras,
    author = "Karnesis, Nikolaos and Katz, Michael L. and Korsakova, Natalia and Gair, Jonathan R. and Stergioulas, Nikolaos",
    title = "{Eryn: a multipurpose sampler for Bayesian inference}",
    eprint = "2303.02164",
    archivePrefix = "arXiv",
    primaryClass = "astro-ph.IM",
    doi = "10.1093/mnras/stad2939",
    journal = "Mon. Not. R. Astron. Soc.",
    volume = "526",
    number = "4",
    pages = "4814--4830",
    year = "2023"
}

@article{Mehta:2022pcn,
    author = "Mehta, Ajit Kumar and Buonanno, Alessandra and Cotesta, Roberto and Ghosh, Abhirup and Sennett, Noah and Steinhoff, Jan",
    title = "{Tests of general relativity with gravitational-wave observations using a flexible theory-independent method}",
    eprint = "2203.13937",
    archivePrefix = "arXiv",
    primaryClass = "gr-qc",
    reportNumber = "LIGO-P2200083-v2",
    doi = "10.1103/PhysRevD.107.044020",
    journal = "Phys. Rev. D",
    volume = "107",
    number = "4",
    pages = "044020",
    year = "2023"
}

@article{Rinaldi:2025evs,
    author = "Rinaldi, Stefano and Toubiana, Alexandre and Gair, Jonathan R.",
    title = "{Trust the process: mapping data-driven reconstructions to informed models using stochastic processes}",
    eprint = "2506.05153",
    archivePrefix = "arXiv",
    primaryClass = "gr-qc",
    doi = "10.1088/1475-7516/2025/12/031",
    journal = "J. Cosmology Astropart. Phys.",
    volume = "12",
    pages = "031",
    year = "2025"
}

@article{Fabbri:2025faf,
    author = "Fabbri, Cecilia Maria and Gerosa, Davide and Santini, Alessandro and Mould, Matthew and Toubiana, Alexandre and Gair, Jonathan",
    title = "{Reconstructing parametric gravitational-wave population fits from nonparametric results without refitting the data}",
    eprint = "2501.17233",
    archivePrefix = "arXiv",
    primaryClass = "astro-ph.HE",
    doi = "10.1103/PhysRevD.111.104053",
    journal = "Phys. Rev. D",
    volume = "111",
    number = "10",
    pages = "104053",
    year = "2025"
}

@article{Toubiana:2020drf,
    author = "Toubiana, Alexandre and others",
    title = "{Detectable environmental effects in GW190521-like black-hole binaries with LISA}",
    eprint = "2010.06056",
    archivePrefix = "arXiv",
    primaryClass = "astro-ph.HE",
    doi = "10.1103/PhysRevLett.126.101105",
    journal = "Phys. Rev. Lett.",
    volume = "126",
    number = "10",
    pages = "101105",
    year = "2021"
}

@article{Ruan:2018tsw,
    author = "Ruan, Wen-Hong and Guo, Zong-Kuan and Cai, Rong-Gen and Zhang, Yuan-Zhong",
    title = "{Taiji program: Gravitational-wave sources}",
    eprint = "1807.09495",
    archivePrefix = "arXiv",
    primaryClass = "gr-qc",
    doi = "10.1142/S0217751X2050075X",
    journal = "Int. J. Mod. Phys. A",
    volume = "35",
    number = "17",
    pages = "2050075",
    year = "2020"
}

@article{TianQin:2020hid,
    author = "Mei, Jianwei and others",
    collaboration = "TianQin",
    title = "{The TianQin project: current progress on science and technology}",
    eprint = "2008.10332",
    archivePrefix = "arXiv",
    primaryClass = "gr-qc",
    doi = "10.1093/ptep/ptaa114",
    journal = "Prog. Theor. Exp. Phys.",
    volume = "2021",
    number = "5",
    pages = "05A107",
    year = "2021",
    note = "[Erratum: PTEP 2021, 059201 (2021)]"
}

@article{Bachhar:2024olc,
    author = {Bachhar, Ritesh and P{\"u}rrer, Michael and Green, Stephen R.},
    title = "{Incorporating waveform calibration error in gravitational-wave modeling and inference for SEOBNRv4}",
    eprint = "2410.17168",
    archivePrefix = "arXiv",
    primaryClass = "gr-qc",
    doi = "10.1103/PhysRevD.111.084050",
    journal = "Phys. Rev. D",
    volume = "111",
    number = "8",
    pages = "084050",
    year = "2025"
}

@article{Mezzasoma:2025moh,
    author = "Mezzasoma, Simone and Haster, Carl-Johan and Owen, Caroline B. and Cornish, Neil J. and Yunes, Nicol{\'a}s",
    title = "{Uncertainty-aware waveform modeling for high signal-to-noise ratio gravitational-wave inference}",
    eprint = "2503.23304",
    archivePrefix = "arXiv",
    primaryClass = "gr-qc",
    doi = "10.1103/hfq5-gryy",
    journal = "Phys. Rev. D",
    volume = "112",
    number = "4",
    pages = "044057",
    year = "2025"
}

@article{East:2020hgw,
    author = "East, William E. and Ripley, Justin L.",
    title = "{Evolution of Einstein-scalar-Gauss-Bonnet gravity using a modified harmonic formulation}",
    eprint = "2011.03547",
    archivePrefix = "arXiv",
    primaryClass = "gr-qc",
    doi = "10.1103/PhysRevD.103.044040",
    journal = "Phys. Rev. D",
    volume = "103",
    number = "4",
    pages = "044040",
    year = "2021"
}

@article{Held:2025ckb,
    author = "Held, Aaron and Lim, Hyun",
    title = "{Black-hole binaries and waveforms in Quadratic Gravity}",
    eprint = "2503.13428",
    archivePrefix = "arXiv",
    primaryClass = "gr-qc",
    reportNumber = "LA-UR-24-24999",
    month = "3",
    year = "2025"
}

@article{Ripley:2022cdh,
    author = "Ripley, Justin L.",
    title = "{Numerical relativity for Horndeski gravity}",
    eprint = "2207.13074",
    archivePrefix = "arXiv",
    primaryClass = "gr-qc",
    doi = "10.1142/S0218271822300178",
    journal = "Int. J. Mod. Phys. D",
    volume = "31",
    number = "13",
    pages = "2230017",
    year = "2022"
}

@article{Lara:2026xcs,
    author = "Lara, Guillermo and others",
    title = "{Towards long and accurate numerical relativity waveforms of binary black holes beyond general relativity}",
    eprint = "2607.27991",
    archivePrefix = "arXiv",
    primaryClass = "gr-qc",
    month = "7",
    year = "2026"
}

@article{Julie:2024fwy,
    author = "Juli{\'e}, F{\'e}lix-Louis and Pompili, Lorenzo and Buonanno, Alessandra",
    title = "{Inspiral-merger-ringdown waveforms in Einstein-scalar-Gauss-Bonnet gravity within the effective-one-body formalism}",
    eprint = "2406.13654",
    archivePrefix = "arXiv",
    primaryClass = "gr-qc",
    doi = "10.1103/PhysRevD.111.024016",
    journal = "Phys. Rev. D",
    volume = "111",
    number = "2",
    pages = "024016",
    year = "2025"
}

@article{Roy:2025kra,
    author = {Roy, Ayush and K{\"u}chler, Lorenzo and Pound, Adam and Panosso Macedo, Rodrigo},
    title = "{Black Hole Mergers Beyond General Relativity: A Self-Force Approach}",
    eprint = "2510.11793",
    archivePrefix = "arXiv",
    primaryClass = "gr-qc",
    doi = "10.1103/7zjr-l5p8",
    journal = "Phys. Rev. Lett.",
    volume = "136",
    number = "25",
    pages = "251404",
    year = "2026"
}

@article{Corman:2024cdr,
    author = "Corman, Maxence and Lehner, Luis and East, William E. and Dideron, Guillaume",
    title = "{Nonlinear studies of modifications to general relativity: Comparing different approaches}",
    eprint = "2405.15581",
    archivePrefix = "arXiv",
    primaryClass = "gr-qc",
    doi = "10.1103/PhysRevD.110.084048",
    journal = "Phys. Rev. D",
    volume = "110",
    number = "8",
    pages = "084048",
    year = "2024"
}

@article{Kovacs:2020pns,
    author = "Kov{\'a}cs, {\'A}ron D. and Reall, Harvey S.",
    title = "{Well-Posed Formulation of Scalar-Tensor Effective Field Theory}",
    eprint = "2003.04327",
    archivePrefix = "arXiv",
    primaryClass = "gr-qc",
    doi = "10.1103/PhysRevLett.124.221101",
    journal = "Phys. Rev. Lett.",
    volume = "124",
    number = "22",
    pages = "221101",
    year = "2020"
}

@article{LISAConsortiumWaveformWorkingGroup:2023arg,
    author = "Afshordi, Niayesh and others",
    collaboration = "LISA Consortium Waveform Working Group",
    title = "{Waveform modelling for the Laser Interferometer Space Antenna}",
    eprint = "2311.01300",
    archivePrefix = "arXiv",
    primaryClass = "gr-qc",
    doi = "10.1007/s41114-025-00056-1",
    journal = "Living Rev. Relativ.",
    volume = "28",
    number = "1",
    pages = "9",
    year = "2025"
}

@article{Purrer:2019jcp,
    author = {P{\"u}rrer, Michael and Haster, Carl-Johan},
    title = "{Gravitational waveform accuracy requirements for future ground-based detectors}",
    eprint = "1912.10055",
    archivePrefix = "arXiv",
    primaryClass = "gr-qc",
    doi = "10.1103/PhysRevResearch.2.023151",
    journal = "Phys. Rev. Res.",
    volume = "2",
    number = "2",
    pages = "023151",
    year = "2020"
}

@article{LISA:2022kgy,
    author = "Arun, K. G. and others",
    collaboration = "LISA",
    title = "{New horizons for fundamental physics with LISA}",
    eprint = "2205.01597",
    archivePrefix = "arXiv",
    primaryClass = "gr-qc",
    doi = "10.1007/s41114-022-00036-9",
    journal = "Living Rev. Relativ.",
    volume = "25",
    number = "1",
    pages = "4",
    year = "2022"
}

@article{Berti:2015itd,
    author = "Berti, Emanuele and others",
    title = "{Testing General Relativity with Present and Future Astrophysical Observations}",
    eprint = "1501.07274",
    archivePrefix = "arXiv",
    primaryClass = "gr-qc",
    doi = "10.1088/0264-9381/32/24/243001",
    journal = "Class. Quantum Grav.",
    volume = "32",
    pages = "243001",
    year = "2015"
}

@article{Barack:2018yly,
    author = "Barack, Leor and others",
    title = "{Black holes, gravitational waves and fundamental physics: a roadmap}",
    eprint = "1806.05195",
    archivePrefix = "arXiv",
    primaryClass = "gr-qc",
    doi = "10.1088/1361-6382/ab0587",
    journal = "Class. Quantum Grav.",
    volume = "36",
    number = "14",
    pages = "143001",
    year = "2019"
}

@article{Kocsis:2011dr,
    author = "Kocsis, Bence and Yunes, Nicolas and Loeb, Abraham",
    title = "{Observable Signatures of EMRI Black Hole Binaries Embedded in Thin Accretion Disks}",
    eprint = "1104.2322",
    archivePrefix = "arXiv",
    primaryClass = "astro-ph.GA",
    doi = "10.1103/PhysRevD.84.024032",
    journal = "Phys. Rev. D",
    volume = "84",
    pages = "024032",
    year = "2011"
}

@article{Pompili:2024yec,
    author = {Pompili, Lorenzo and Buonanno, Alessandra and P{\"u}rrer, Michael},
    title = "{Accounting for numerical-relativity calibration uncertainty in gravitational-wave modeling and inference}",
    eprint = "2410.16859",
    archivePrefix = "arXiv",
    primaryClass = "gr-qc",
    doi = "10.1103/5kbh-83k7",
    journal = "Phys. Rev. D",
    volume = "112",
    number = "4",
    pages = "044062",
    year = "2025"
}

@article{Kumar:2025nwb,
    author = "Kumar, Sumit and Melching, Max and Ohme, Frank",
    title = "{Accounting for the known unknowns: A parametric framework to incorporate systematic waveform errors in gravitational-wave parameter estimation}",
    eprint = "2502.17400",
    archivePrefix = "arXiv",
    primaryClass = "gr-qc",
    doi = "10.1103/nkq9-zh2y",
    journal = "Phys. Rev. D",
    volume = "112",
    number = "10",
    pages = "104071",
    year = "2025"
}

@article{Kumar:2026ckp,
    author = "Kumar, Sumit and Melching, Max and Ohme, Frank and Narola, Harsh and Dooney, Tom and Van Den Broeck, Chris",
    title = "{Mitigating Systematic Errors in Parameter Estimation of Binary Black Hole Mergers in O1-O3 LIGO-Virgo Data}",
    eprint = "2604.21859",
    archivePrefix = "arXiv",
    primaryClass = "astro-ph.HE",
    month = "4",
    year = "2026"
}

@article{Dang:2023xkj,
    author = "Dang, Yixuan and Wang, Ziming and Liang, Dicong and Shao, Lijing",
    title = "{Impact of Overlapping Signals on Parameterized Post-Newtonian Coefficients in Tests of Gravity}",
    eprint = "2311.16184",
    archivePrefix = "arXiv",
    primaryClass = "astro-ph.IM",
    doi = "10.3847/1538-4357/ad2e00",
    journal = "Astrophys. J.",
    volume = "964",
    number = "2",
    pages = "194",
    year = "2024"
}

@article{Himemoto:2021ukb,
    author = "Himemoto, Yoshiaki and Nishizawa, Atsushi and Taruya, Atsushi",
    title = "{Impacts of overlapping gravitational-wave signals on the parameter estimation: Toward the search for cosmological backgrounds}",
    eprint = "2103.14816",
    archivePrefix = "arXiv",
    primaryClass = "gr-qc",
    reportNumber = "YITP-21-14",
    doi = "10.1103/PhysRevD.104.044010",
    journal = "Phys. Rev. D",
    volume = "104",
    number = "4",
    pages = "044010",
    year = "2021"
}

@article{Pizzati:2021apa,
    author = "Pizzati, Elia and Sachdev, Surabhi and Gupta, Anuradha and Sathyaprakash, Bangalore",
    title = "{Toward inference of overlapping gravitational-wave signals}",
    eprint = "2102.07692",
    archivePrefix = "arXiv",
    primaryClass = "gr-qc",
    doi = "10.1103/PhysRevD.105.104016",
    journal = "Phys. Rev. D",
    volume = "105",
    number = "10",
    pages = "104016",
    year = "2022"
}

@article{Relton:2021cax,
    author = "Relton, Philip and Raymond, Vivien",
    title = "{Parameter estimation bias from overlapping binary black hole events in second generation interferometers}",
    eprint = "2103.16225",
    archivePrefix = "arXiv",
    primaryClass = "gr-qc",
    reportNumber = "LIGO-P2100074",
    doi = "10.1103/PhysRevD.104.084039",
    journal = "Phys. Rev. D",
    volume = "104",
    number = "8",
    pages = "084039",
    year = "2021"
}

@article{Janquart:2022fzz,
    author = "Janquart, Justin and Baka, Tomasz and Samajdar, Anuradha and Dietrich, Tim and Van Den Broeck, Chris",
    title = "{Analyses of overlapping gravitational wave signals using hierarchical subtraction and joint parameter estimation}",
    eprint = "2211.01304",
    archivePrefix = "arXiv",
    primaryClass = "gr-qc",
    doi = "10.1093/mnras/stad1542",
    journal = "Mon. Not. R. Astron. Soc.",
    volume = "523",
    number = "2",
    pages = "1699--1710",
    year = "2023"
}

@article{Samajdar:2021egv,
    author = "Samajdar, Anuradha and Janquart, Justin and Van Den Broeck, Chris and Dietrich, Tim",
    title = "{Biases in parameter estimation from overlapping gravitational-wave signals in the third-generation detector era}",
    eprint = "2102.07544",
    archivePrefix = "arXiv",
    primaryClass = "gr-qc",
    doi = "10.1103/PhysRevD.104.044003",
    journal = "Phys. Rev. D",
    volume = "104",
    number = "4",
    pages = "044003",
    year = "2021"
}

@article{Zhong:2022ylh,
    author = "Zhong, Haowen and Ormiston, Rich and Mandic, Vuk",
    title = "{Detecting cosmological gravitational wave background after removal of compact binary coalescences in future gravitational wave detectors}",
    eprint = "2209.11877",
    archivePrefix = "arXiv",
    primaryClass = "gr-qc",
    doi = "10.1103/PhysRevD.107.064048",
    journal = "Phys. Rev. D",
    volume = "107",
    number = "6",
    pages = "064048",
    year = "2023",
    note = "[Erratum: Phys.Rev.D 108, 089902 (2023)]"
}

@article{Zhong:2024dss,
    author = "Zhong, Haowen and Zhou, Bei and Reali, Luca and Berti, Emanuele and Mandic, Vuk",
    title = "{Searching for cosmological stochastic backgrounds by notching out resolvable compact binary foregrounds with next-generation gravitational-wave detectors}",
    eprint = "2406.10757",
    archivePrefix = "arXiv",
    primaryClass = "gr-qc",
    reportNumber = "FERMILAB-PUB-24-0271-T",
    doi = "10.1103/PhysRevD.110.064047",
    journal = "Phys. Rev. D",
    volume = "110",
    number = "6",
    pages = "064047",
    year = "2024"
}

@article{Zhou:2022nmt,
    author = "Zhou, Bei and Reali, Luca and Berti, Emanuele and {\c{C}}al{\i}{\c{s}}kan, Mesut and Creque-Sarbinowski, Cyril and Kamionkowski, Marc and Sathyaprakash, B. S.",
    title = "{Subtracting compact binary foregrounds to search for subdominant gravitational-wave backgrounds in next-generation ground-based observatories}",
    eprint = "2209.01310",
    archivePrefix = "arXiv",
    primaryClass = "gr-qc",
    doi = "10.1103/PhysRevD.108.064040",
    journal = "Phys. Rev. D",
    volume = "108",
    number = "6",
    pages = "064040",
    year = "2023"
}

@article{Bavera:2021wmw,
    author = "Bavera, Simone S. and Franciolini, Gabriele and Cusin, Giulia and Riotto, Antonio and Zevin, Michael and Fragos, Tassos",
    title = "{Stochastic gravitational-wave background as a tool for investigating multi-channel astrophysical and primordial black-hole mergers}",
    eprint = "2109.05836",
    archivePrefix = "arXiv",
    primaryClass = "astro-ph.CO",
    doi = "10.1051/0004-6361/202142208",
    journal = "Astron. Astrophys.",
    volume = "660",
    pages = "A26",
    year = "2022"
}

@article{Johnson:2024foj,
    author = "Johnson, Aaron D. and Chatziioannou, Katerina and Farr, Will M.",
    title = "{Source confusion from neutron star binaries in ground-based gravitational wave detectors is minimal}",
    eprint = "2402.06836",
    archivePrefix = "arXiv",
    primaryClass = "gr-qc",
    doi = "10.1103/PhysRevD.109.084015",
    journal = "Phys. Rev. D",
    volume = "109",
    number = "8",
    pages = "084015",
    year = "2024"
}

@article{Littenberg:2023xpl,
    author = "Littenberg, Tyson B. and Cornish, Neil J.",
    title = "{Prototype global analysis of LISA data with multiple source types}",
    eprint = "2301.03673",
    archivePrefix = "arXiv",
    primaryClass = "gr-qc",
    doi = "10.1103/PhysRevD.107.063004",
    journal = "Phys. Rev. D",
    volume = "107",
    number = "6",
    pages = "063004",
    year = "2023"
}

@article{Katz:2024oqg,
    author = "Katz, Michael L. and Karnesis, Nikolaos and Korsakova, Natalia and Gair, Jonathan R. and Stergioulas, Nikolaos",
    title = "{Efficient GPU-accelerated multisource global fit pipeline for LISA data analysis}",
    eprint = "2405.04690",
    archivePrefix = "arXiv",
    primaryClass = "gr-qc",
    doi = "10.1103/PhysRevD.111.024060",
    journal = "Phys. Rev. D",
    volume = "111",
    number = "2",
    pages = "024060",
    year = "2025"
}

@article{Strub:2024kbe,
    author = {Strub, Stefan H. and Ferraioli, Luigi and Schmelzbach, C{\'e}dric and St{\"a}hler, Simon C. and Giardini, Domenico},
    title = "{Global analysis of LISA data with Galactic binaries and massive black hole binaries}",
    eprint = "2403.15318",
    archivePrefix = "arXiv",
    primaryClass = "gr-qc",
    doi = "10.1103/PhysRevD.110.024005",
    journal = "Phys. Rev. D",
    volume = "110",
    number = "2",
    pages = "024005",
    year = "2024"
}

@article{Cornish:2005qw,
    author = "Cornish, Neil J. and Crowder, Jeff",
    title = "{LISA data analysis using MCMC methods}",
    eprint = "gr-qc/0506059",
    archivePrefix = "arXiv",
    doi = "10.1103/PhysRevD.72.043005",
    journal = "Phys. Rev. D",
    volume = "72",
    pages = "043005",
    year = "2005"
}

@article{Deng:2025wgk,
    author = "Deng, Senwen and Babak, Stanislav and Le Jeune, Maude and Marsat, Sylvain and Plagnol, {\'E}ric and Sartirana, Andrea",
    title = "{Modular global-fit pipeline for LISA data analysis}",
    eprint = "2501.10277",
    archivePrefix = "arXiv",
    primaryClass = "gr-qc",
    doi = "10.1103/PhysRevD.111.103014",
    journal = "Phys. Rev. D",
    volume = "111",
    number = "10",
    pages = "103014",
    year = "2025"
}

@article{Barausse:2014tra,
    author = "Barausse, Enrico and Cardoso, Vitor and Pani, Paolo",
    title = "{Can environmental effects spoil precision gravitational-wave astrophysics?}",
    eprint = "1404.7149",
    archivePrefix = "arXiv",
    primaryClass = "gr-qc",
    doi = "10.1103/PhysRevD.89.104059",
    journal = "Phys. Rev. D",
    volume = "89",
    number = "10",
    pages = "104059",
    year = "2014"
}

@article{Li:2011cg,
    author = "Li, T. G. F. and Del Pozzo, W. and Vitale, S. and Van Den Broeck, C. and Agathos, M. and Veitch, J. and Grover, K. and Sidery, T. and Sturani, R. and Vecchio, A.",
    title = "{Towards a generic test of the strong field dynamics of general relativity using compact binary coalescence}",
    eprint = "1110.0530",
    archivePrefix = "arXiv",
    primaryClass = "gr-qc",
    doi = "10.1103/PhysRevD.85.082003",
    journal = "Phys. Rev. D",
    volume = "85",
    pages = "082003",
    year = "2012"
}

@article{Li:2011vx,
    author = "Li, T. G. F. and Del Pozzo, W. and Vitale, S. and Van Den Broeck, C. and Agathos, M. and Veitch, J. and Grover, K. and Sidery, T. and Sturani, R. and Vecchio, A.",
    editor = "Hannam, Mark and Sutton, Patrick and Hild, Stefan and van den Broeck, Chris",
    title = "{Towards a generic test of the strong field dynamics of general relativity using compact binary coalescence: Further investigations}",
    eprint = "1111.5274",
    archivePrefix = "arXiv",
    primaryClass = "gr-qc",
    doi = "10.1088/1742-6596/363/1/012028",
    journal = "J. Phys. Conf. Ser.",
    volume = "363",
    pages = "012028",
    year = "2012"
}

@article{Mishra:2010tp,
    author = "Mishra, Chandra Kant and Arun, K. G. and Iyer, Bala R. and Sathyaprakash, B. S.",
    title = "{Parametrized tests of post-Newtonian theory using Advanced LIGO and Einstein Telescope}",
    eprint = "1005.0304",
    archivePrefix = "arXiv",
    primaryClass = "gr-qc",
    doi = "10.1103/PhysRevD.82.064010",
    journal = "Phys. Rev. D",
    volume = "82",
    pages = "064010",
    year = "2010"
}

@article{Yunes:2009ke,
    author = "Yunes, Nicolas and Pretorius, Frans",
    title = "{Fundamental Theoretical Bias in Gravitational Wave Astrophysics and the Parameterized Post-Einsteinian Framework}",
    eprint = "0909.3328",
    archivePrefix = "arXiv",
    primaryClass = "gr-qc",
    doi = "10.1103/PhysRevD.80.122003",
    journal = "Phys. Rev. D",
    volume = "80",
    pages = "122003",
    year = "2009"
}

@article{Arun:2006yw,
    author = "Arun, K. G. and Iyer, Bala R. and Qusailah, M. S. S. and Sathyaprakash, B. S.",
    title = "{Testing post-Newtonian theory with gravitational wave observations}",
    eprint = "gr-qc/0604018",
    archivePrefix = "arXiv",
    doi = "10.1088/0264-9381/23/9/L01",
    journal = "Class. Quantum Grav.",
    volume = "23",
    pages = "L37--L43",
    year = "2006"
}

@article{Arun:2006hn,
    author = "Arun, K. G. and Iyer, Bala R. and Qusailah, M. S. S. and Sathyaprakash, B. S.",
    title = "{Probing the non-linear structure of general relativity with black hole binaries}",
    eprint = "gr-qc/0604067",
    archivePrefix = "arXiv",
    doi = "10.1103/PhysRevD.74.024006",
    journal = "Phys. Rev. D",
    volume = "74",
    pages = "024006",
    year = "2006"
}

@article{LISA:2024hlh,
    author = "Colpi, Monica and others",
    collaboration = "LISA",
    title = "{LISA Definition Study Report}",
    eprint = "2402.07571",
    archivePrefix = "arXiv",
    primaryClass = "astro-ph.CO",
    month = "2",
    year = "2024"
}

@article{LISA:2017pwj,
    author = "Amaro-Seoane, Pau and others",
    collaboration = "LISA",
    title = "{Laser Interferometer Space Antenna}",
    eprint = "1702.00786",
    archivePrefix = "arXiv",
    primaryClass = "astro-ph.IM",
    month = "2",
    year = "2017"
}

@article{ET:2025xjr,
    author = "Abac, Adrian and others",
    collaboration = "ET",
    title = "{The Science of the Einstein Telescope}",
    eprint = "2503.12263",
    archivePrefix = "arXiv",
    primaryClass = "gr-qc",
    reportNumber = "ET-0036C-25",
    doi = "10.1088/1475-7516/2026/03/081",
    journal = "J. Cosmology Astropart. Phys.",
    volume = "03",
    pages = "081",
    year = "2026"
}

@article{Garg:2024oeu,
    author = "Garg, Mudit and Derdzinski, Andrea and Tiwari, Shubhanshu and Gair, Jonathan and Mayer, Lucio",
    title = "{Measuring eccentricity and gas-induced perturbation from gravitational waves of LISA massive black hole binaries}",
    eprint = "2402.14058",
    archivePrefix = "arXiv",
    primaryClass = "astro-ph.GA",
    doi = "10.1093/mnras/stae1764",
    journal = "Mon. Not. R. Astron. Soc.",
    volume = "532",
    number = "4",
    pages = "4060--4074",
    year = "2024"
}

@article{Garg:2024qxq,
    author = "Garg, Mudit and Sberna, Laura and Speri, Lorenzo and Duque, Francisco and Gair, Jonathan",
    title = "{Systematics in tests of general relativity using LISA massive black hole binaries}",
    eprint = "2410.02910",
    archivePrefix = "arXiv",
    primaryClass = "astro-ph.GA",
    doi = "10.1093/mnras/stae2605",
    journal = "Mon. Not. R. Astron. Soc.",
    volume = "535",
    number = "4",
    pages = "3283--3292",
    year = "2024"
}

@article{Krishnendu:2017shb,
    author = "Krishnendu, N. V. and Arun, K. G. and Mishra, Chandra Kant",
    title = "{Testing the binary black hole nature of a compact binary coalescence}",
    eprint = "1701.06318",
    archivePrefix = "arXiv",
    primaryClass = "gr-qc",
    doi = "10.1103/PhysRevLett.119.091101",
    journal = "Phys. Rev. Lett.",
    volume = "119",
    number = "9",
    pages = "091101",
    year = "2017"
}

@article{Yunes:2016jcc,
    author = "Yunes, Nicolas and Yagi, Kent and Pretorius, Frans",
    title = "{Theoretical Physics Implications of the Binary Black-Hole Mergers GW150914 and GW151226}",
    eprint = "1603.08955",
    archivePrefix = "arXiv",
    primaryClass = "gr-qc",
    doi = "10.1103/PhysRevD.94.084002",
    journal = "Phys. Rev. D",
    volume = "94",
    number = "8",
    pages = "084002",
    year = "2016"
}

@article{Poisson:1997ha,
    author = "Poisson, Eric",
    title = "{Gravitational waves from inspiraling compact binaries: The Quadrupole moment term}",
    eprint = "gr-qc/9709032",
    archivePrefix = "arXiv",
    doi = "10.1103/PhysRevD.57.5287",
    journal = "Phys. Rev. D",
    volume = "57",
    pages = "5287--5290",
    year = "1998"
}

@article{Punturo:2010zz,
    author = "Punturo, M. and others",
    editor = "Ricci, Fulvio",
    title = "{The Einstein Telescope: A third-generation gravitational wave observatory}",
    doi = "10.1088/0264-9381/27/19/194002",
    journal = "Class. Quantum Grav.",
    volume = "27",
    pages = "194002",
    year = "2010"
}

@article{Evans:2021gyd,
    author = "Evans, Matthew and others",
    title = "{A Horizon Study for Cosmic Explorer: Science, Observatories, and Community}",
    eprint = "2109.09882",
    archivePrefix = "arXiv",
    primaryClass = "astro-ph.IM",
    reportNumber = "CE-P2100003-v7, Cosmic Explorer technical report CE-P2100003-v6",
    month = "9",
    year = "2021"
}

@article{Reitze:2019iox,
    author = "Reitze, David and others",
    title = "{Cosmic Explorer: The U.S. Contribution to Gravitational-Wave Astronomy beyond LIGO}",
    eprint = "1907.04833",
    archivePrefix = "arXiv",
    primaryClass = "astro-ph.IM",
    reportNumber = "LIGO-P1900316",
    journal = "Bull. Am. Astron. Soc.",
    volume = "51",
    number = "7",
    pages = "035",
    year = "2019"
}

@article{Marsat:2020rtl,
    author = "Marsat, Sylvain and Baker, John G. and Dal Canton, Tito",
    title = "{Exploring the Bayesian parameter estimation of binary black holes with LISA}",
    eprint = "2003.00357",
    archivePrefix = "arXiv",
    primaryClass = "gr-qc",
    doi = "10.1103/PhysRevD.103.083011",
    journal = "Phys. Rev. D",
    volume = "103",
    number = "8",
    pages = "083011",
    year = "2021"
}

@article{LIGOScientific:2026oim,
    author = "Abac, A. G. and others",
    collaboration = "LIGO Scientific, VIRGO, KAGRA",
    title = "{GWTC-5.0: Tests of General Relativity}",
    eprint = "2607.19293",
    archivePrefix = "arXiv",
    primaryClass = "gr-qc",
    reportNumber = "LIGO-P2500781",
    month = "7",
    year = "2026"
}

@article{LIGOScientific:2026qni,
    author = "Abac, A. G. and others",
    collaboration = "LIGO Scientific, VIRGO, KAGRA",
    title = "{GWTC-4.0: Tests of General Relativity. I. Overview and General Tests}",
    eprint = "2603.19019",
    archivePrefix = "arXiv",
    primaryClass = "gr-qc",
    reportNumber = "LIGO-P2500065",
    month = "3",
    year = "2026"
}

@article{LIGOScientific:2026fcf,
    author = "Abac, A. G. and others",
    collaboration = "LIGO Scientific, VIRGO, KAGRA",
    title = "{GWTC-4.0: Tests of General Relativity. II. Parameterized Tests}",
    eprint = "2603.19020",
    archivePrefix = "arXiv",
    primaryClass = "gr-qc",
    reportNumber = "LIGO-P2500066",
    month = "3",
    year = "2026"
}

@article{Maggio:2022hre,
    author = "Maggio, Elisa and Silva, Hector O. and Buonanno, Alessandra and Ghosh, Abhirup",
    title = "{Tests of general relativity in the nonlinear regime: A parametrized plunge-merger-ringdown gravitational waveform model}",
    eprint = "2212.09655",
    archivePrefix = "arXiv",
    primaryClass = "gr-qc",
    reportNumber = "LIGO-P2200377",
    doi = "10.1103/PhysRevD.108.024043",
    journal = "Phys. Rev. D",
    volume = "108",
    number = "2",
    pages = "024043",
    year = "2023"
}

@article{Cornish:2011ys,
    author = "Cornish, Neil and Sampson, Laura and Yunes, Nicolas and Pretorius, Frans",
    title = "{Gravitational Wave Tests of General Relativity with the Parameterized Post-Einsteinian Framework}",
    eprint = "1105.2088",
    archivePrefix = "arXiv",
    primaryClass = "gr-qc",
    doi = "10.1103/PhysRevD.84.062003",
    journal = "Phys. Rev. D",
    volume = "84",
    pages = "062003",
    year = "2011"
}

@article{Pompili:2025cdc,
    author = "Pompili, Lorenzo and Maggio, Elisa and Silva, Hector O. and Buonanno, Alessandra",
    title = "{Parametrized spin-precessing inspiral-merger-ringdown waveform model for tests of general relativity}",
    eprint = "2504.10130",
    archivePrefix = "arXiv",
    primaryClass = "gr-qc",
    doi = "10.1103/ng8w-98sz",
    journal = "Phys. Rev. D",
    volume = "111",
    number = "12",
    pages = "124040",
    year = "2025"
}

@article{Duque:2026jop,
    author = "Duque, Francisco and Gair, Jonathan",
    title = "{Deglobalising the fit: how to search for physics beyond vacuum General Relativity in LISA catalogues}",
    eprint = "2610.27069",
    archivePrefix = "arXiv",
    primaryClass = "gr-qc",
    month = "10",
    year = "2026"
}

@article{Brito:2018rfr,
    author = "Brito, Richard and Buonanno, Alessandra and Raymond, Vivien",
    title = "{Black-hole Spectroscopy by Making Full Use of Gravitational-Wave Modeling}",
    eprint = "1805.00293",
    archivePrefix = "arXiv",
    primaryClass = "gr-qc",
    doi = "10.1103/PhysRevD.98.084038",
    journal = "Phys. Rev. D",
    volume = "98",
    number = "8",
    pages = "084038",
    year = "2018"
}

@article{Roy:2025gzv,
    author = "Roy, Soumen and Haney, Maria and Pratten, Geraint and T. H. Pang, Peter and Van Den Broeck, Chris",
    title = "{Improved parametrized test of general relativity using the IMRPhenomX waveform family: Including higher harmonics and precession}",
    eprint = "2504.21147",
    archivePrefix = "arXiv",
    primaryClass = "gr-qc",
    reportNumber = "LIGO DCC P2500034",
    doi = "10.1103/855k-sys5",
    journal = "Phys. Rev. D",
    volume = "113",
    number = "2",
    pages = "024016",
    year = "2026"
}

@article{Agrawal:2026ohy,
    author = "Agrawal, Rishav and Allietta, Cl{\'e}mence and Burke, Ollie and Chua, Alvin J. K.",
    title = "{Untangling Extreme Mass Ratio Inspirals and Massive Black Hole Binaries in LISA Data}",
    eprint = "2610.27642",
    archivePrefix = "arXiv",
    primaryClass = "gr-qc",
    month = "10",
    year = "2026"
}

@article{Meidam:2017dgf,
    author = "Meidam, Jeroen and others",
    title = "{Parametrized tests of the strong-field dynamics of general relativity using gravitational wave signals from coalescing binary black holes: Fast likelihood calculations and sensitivity of the method}",
    eprint = "1712.08772",
    archivePrefix = "arXiv",
    primaryClass = "gr-qc",
    doi = "10.1103/PhysRevD.97.044033",
    journal = "Phys. Rev. D",
    volume = "97",
    number = "4",
    pages = "044033",
    year = "2018"
}

@article{Ghosh:2017gfp,
    author = "Ghosh, Abhirup and Johnson-Mcdaniel, Nathan K. and Ghosh, Archisman and Mishra, Chandra Kant and Ajith, Parameswaran and Del Pozzo, Walter and Berry, Christopher P. L. and Nielsen, Alex B. and London, Lionel",
    title = "{Testing general relativity using gravitational wave signals from the inspiral, merger and ringdown of binary black holes}",
    eprint = "1704.06784",
    archivePrefix = "arXiv",
    primaryClass = "gr-qc",
    reportNumber = "LIGO-P1700006, ICTS-2017-3",
    doi = "10.1088/1361-6382/aa972e",
    journal = "Class. Quantum Grav.",
    volume = "35",
    number = "1",
    pages = "014002",
    year = "2018"
}

@article{Ghosh:2016qgn,
    author = "Ghosh, Abhirup and others",
    title = "{Testing general relativity using golden black-hole binaries}",
    eprint = "1602.02453",
    archivePrefix = "arXiv",
    primaryClass = "gr-qc",
    reportNumber = "LIGO-P1500185-V10, ICTS-2016-1, LIGO-P1500185-V11",
    doi = "10.1103/PhysRevD.94.021101",
    journal = "Phys. Rev. D",
    volume = "94",
    number = "2",
    pages = "021101",
    year = "2016"
}

@article{LIGOScientific:2026wpt,
    author = "Abac, A. G. and others",
    collaboration = "LIGO Scientific, VIRGO, KAGRA",
    title = "{GWTC-4.0: Tests of General Relativity. III. Tests of the Remnants}",
    eprint = "2603.19021",
    archivePrefix = "arXiv",
    primaryClass = "gr-qc",
    reportNumber = "LIGO-P2500067",
    month = "3",
    year = "2026"
}

@article{Yunes:2025xwp,
    author = "Yunes, Nicol{\'a}s and Siemens, Xavier and Yagi, Kent",
    title = "{Gravitational-wave tests of general relativity with ground-based detectors and pulsar-timing arrays}",
    doi = "10.1007/s41114-024-00054-9",
    journal = "Living Rev. Relativ.",
    volume = "28",
    number = "1",
    pages = "3",
    year = "2025"
}

@article{Datta:2022izc,
    author = "Datta, Sayantani and Saleem, M. and Arun, K. G. and Sathyaprakash, B. S.",
    title = "{Multiparameter tests of general relativity using a principle component analysis with next-generation gravitational-wave detectors}",
    eprint = "2208.07757",
    archivePrefix = "arXiv",
    primaryClass = "gr-qc",
    doi = "10.1103/PhysRevD.109.044036",
    journal = "Phys. Rev. D",
    volume = "109",
    number = "4",
    pages = "044036",
    year = "2024"
}

@article{Mahapatra:2025cwk,
    author = "Mahapatra, Parthapratim and others",
    title = "{Confronting general relativity with principal component analysis: Simulations and results from GWTC-3 events}",
    eprint = "2508.06862",
    archivePrefix = "arXiv",
    primaryClass = "gr-qc",
    reportNumber = "LIGO preprint number P2500459",
    doi = "10.1103/c1sj-jc4v",
    journal = "Phys. Rev. D",
    volume = "112",
    number = "10",
    pages = "104007",
    year = "2025"
}

@article{Xie:2024ubm,
    author = "Xie, Yiqi and Chatterjee, Deep and Narayan, Gautham and Yunes, Nicol{\'a}s",
    title = "{Neural post-Einsteinian framework for efficient theory-agnostic tests of general relativity with gravitational waves}",
    eprint = "2403.18936",
    archivePrefix = "arXiv",
    primaryClass = "gr-qc",
    doi = "10.1103/PhysRevD.110.024036",
    journal = "Phys. Rev. D",
    volume = "110",
    number = "2",
    pages = "024036",
    year = "2024"
}

@article{Peters:1964zz,
    author = "Peters, P. C.",
    title = "{Gravitational Radiation and the Motion of Two Point Masses}",
    doi = "10.1103/PhysRev.136.B1224",
    journal = "Phys. Rev.",
    volume = "136",
    pages = "B1224--B1232",
    year = "1964"
}

@article{Yunes:2009yz,
    author = "Yunes, Nicolas and Arun, K. G. and Berti, Emanuele and Will, Clifford M.",
    title = "{Post-Circular Expansion of Eccentric Binary Inspirals: Fourier-Domain Waveforms in the Stationary Phase Approximation}",
    eprint = "0906.0313",
    archivePrefix = "arXiv",
    primaryClass = "gr-qc",
    doi = "10.1103/PhysRevD.80.084001",
    journal = "Phys. Rev. D",
    volume = "80",
    number = "8",
    pages = "084001",
    year = "2009",
    note = "[Erratum: Phys.Rev.D 89, 109901 (2014)]"
}

@article{Schmidt:2012rh,
    author = "Schmidt, Patricia and Hannam, Mark and Husa, Sascha",
    title = "{Towards models of gravitational waveforms from generic binaries: A simple approximate mapping between precessing and non-precessing inspiral signals}",
    eprint = "1207.3088",
    archivePrefix = "arXiv",
    primaryClass = "gr-qc",
    doi = "10.1103/PhysRevD.86.104063",
    journal = "Phys. Rev. D",
    volume = "86",
    pages = "104063",
    year = "2012"
}

@article{Hannam:2013oca,
    author = {Hannam, Mark and Schmidt, Patricia and Boh{\'e}, Alejandro and Haegel, Le{\"\i}la and Husa, Sascha and Ohme, Frank and Pratten, Geraint and P{\"u}rrer, Michael},
    title = "{Simple Model of Complete Precessing Black-Hole-Binary Gravitational Waveforms}",
    eprint = "1308.3271",
    archivePrefix = "arXiv",
    primaryClass = "gr-qc",
    doi = "10.1103/PhysRevLett.113.151101",
    journal = "Phys. Rev. Lett.",
    volume = "113",
    number = "15",
    pages = "151101",
    year = "2014"
}

@article{Khan:2015jqa,
    author = {Khan, Sebastian and Husa, Sascha and Hannam, Mark and Ohme, Frank and P{\"u}rrer, Michael and Jim{\'e}nez Forteza, Xisco and Boh{\'e}, Alejandro},
    title = "{Frequency-domain gravitational waves from nonprecessing black-hole binaries. II. A phenomenological model for the advanced detector era}",
    eprint = "1508.07253",
    archivePrefix = "arXiv",
    primaryClass = "gr-qc",
    doi = "10.1103/PhysRevD.93.044007",
    journal = "Phys. Rev. D",
    volume = "93",
    number = "4",
    pages = "044007",
    year = "2016"
}

@article{London:2017bcn,
    author = "London, Lionel and Khan, Sebastian and Fauchon-Jones, Edward and Garc{\'\i}a, Cecilio and Hannam, Mark and Husa, Sascha and Jim{\'e}nez-Forteza, Xisco and Kalaghatgi, Chinmay and Ohme, Frank and Pannarale, Francesco",
    title = "{First higher-multipole model of gravitational waves from spinning and coalescing black-hole binaries}",
    eprint = "1708.00404",
    archivePrefix = "arXiv",
    primaryClass = "gr-qc",
    doi = "10.1103/PhysRevLett.120.161102",
    journal = "Phys. Rev. Lett.",
    volume = "120",
    number = "16",
    pages = "161102",
    year = "2018"
}

@article{Akima:1970,
    author = "Akima, Hiroshi",
    title = "{A New Method of Interpolation and Smooth Curve Fitting Based on Local Procedures}",
    doi = "10.1145/321607.321609",
    journal = "J. ACM",
    volume = "17",
    number = "4",
    pages = "589--602",
    year = "1970"
}

@article{Santini:2025iuj,
    author = "Santini, Alessandro and Muratore, Martina and Gair, Jonathan and Hartwig, Olaf",
    title = "{Flexible, GPU-accelerated approach for the joint characterization of LISA instrumental noise and stochastic gravitational wave backgrounds}",
    eprint = "2507.06300",
    archivePrefix = "arXiv",
    primaryClass = "gr-qc",
    doi = "10.1103/csx9-9trp",
    journal = "Phys. Rev. D",
    volume = "112",
    number = "8",
    pages = "084050",
    year = "2025"
}

@article{Hoy:2026zly,
    author = "Hoy, Charlie and Bayley, Joseph and Burke, Ollie and Nuttall, Laura K.",
    title = "{Noisy pipelines II: Non-parametric Noise Inference for LISA}",
    eprint = "2611.03911",
    archivePrefix = "arXiv",
    primaryClass = "gr-qc",
    month = "11",
    year = "2026"
}

@article{Moore:2014pda,
    author = "Moore, Christopher J. and Gair, Jonathan R.",
    title = "{Novel Method for Incorporating Model Uncertainties into Gravitational Wave Parameter Estimates}",
    eprint = "1412.3657",
    archivePrefix = "arXiv",
    primaryClass = "gr-qc",
    doi = "10.1103/PhysRevLett.113.251101",
    journal = "Phys. Rev. Lett.",
    volume = "113",
    pages = "251101",
    year = "2014"
}

@article{Moore:2015sza,
    author = "Moore, Christopher J. and Berry, Christopher P. L. and Chua, Alvin J. K. and Gair, Jonathan R.",
    title = "{Improving gravitational-wave parameter estimation using Gaussian process regression}",
    eprint = "1509.04066",
    archivePrefix = "arXiv",
    primaryClass = "gr-qc",
    reportNumber = "LIGO-P1500162",
    doi = "10.1103/PhysRevD.93.064001",
    journal = "Phys. Rev. D",
    volume = "93",
    number = "6",
    pages = "064001",
    year = "2016"
}

@article{Rinaldi:2021bhm,
    author = "Rinaldi, Stefano and Del Pozzo, Walter",
    title = "{(H)DPGMM: a hierarchy of Dirichlet process Gaussian mixture models for the inference of the black hole mass function}",
    eprint = "2109.05960",
    archivePrefix = "arXiv",
    primaryClass = "astro-ph.IM",
    doi = "10.1093/mnras/stab3224",
    journal = "Mon. Not. Roy. Astron. Soc.",
    volume = "509",
    number = "4",
    pages = "5454--5466",
    year = "2021"
}

@article{Edelman:2022ydv,
    author = "Edelman, Bruce and Farr, Ben and Doctor, Zoheyr",
    title = "{Cover Your Basis: Comprehensive Data-driven Characterization of the Binary Black Hole Population}",
    eprint = "2210.12834",
    archivePrefix = "arXiv",
    primaryClass = "astro-ph.HE",
    reportNumber = "LIGO-P2200312",
    doi = "10.3847/1538-4357/acb5ed",
    journal = "Astrophys. J.",
    volume = "946",
    number = "1",
    pages = "16",
    year = "2023"
}

@article{LIGOScientific:2026ctl,
    author = "Abac, A. G. and others",
    collaboration = "LIGO Scientific, VIRGO, KAGRA",
    title = "{GWTC-5.0: Population Properties of Merging Compact Binaries}",
    eprint = "2605.27226",
    archivePrefix = "arXiv",
    primaryClass = "astro-ph.HE",
    reportNumber = "LIGO-P2600045",
    month = "5",
    year = "2026"
}

@article{Callister:2023tgi,
    author = "Callister, Thomas A. and Farr, Will M.",
    title = "{Parameter-Free Tour of the Binary Black Hole Population}",
    eprint = "2302.07289",
    archivePrefix = "arXiv",
    primaryClass = "astro-ph.HE",
    doi = "10.1103/PhysRevX.14.021005",
    journal = "Phys. Rev. X",
    volume = "14",
    number = "2",
    pages = "021005",
    year = "2024"
}

@article{Copparoni:2025jhq,
    author = "Copparoni, Lorenzo and Barausse, Enrico and Speri, Lorenzo and Sberna, Laura and Derdzinski, Andrea",
    title = "{Implications of stochastic gas torques for asymmetric binaries in the LISA band}",
    eprint = "2502.10087",
    archivePrefix = "arXiv",
    primaryClass = "gr-qc",
    doi = "10.1103/PhysRevD.111.104079",
    journal = "Phys. Rev. D",
    volume = "111",
    number = "10",
    pages = "104079",
    year = "2025"
}

@article{Garg:2026xgp,
    author = "Garg, Mudit and Jiang, Yan-Fei",
    title = "{MRI Turbulence versus $α$-Viscosity in Circumbinary Disks: Implications for Gravitational-Wave Dephasing and Accretion Variability}",
    eprint = "2610.17212",
    archivePrefix = "arXiv",
    primaryClass = "astro-ph.HE",
    month = "10",
    year = "2026"
}

@article{Lai:2022ylu,
    author = "Lai, Dong and Mu{\~n}oz, Diego J.",
    title = "{Circumbinary Accretion: From Binary Stars to Massive Binary Black Holes}",
    eprint = "2211.00028",
    archivePrefix = "arXiv",
    primaryClass = "astro-ph.HE",
    doi = "10.1146/annurev-astro-052622-022933",
    journal = "Annu. Rev. Astron. Astrophys.",
    volume = "61",
    pages = "517--560",
    year = "2023"
}

@article{Yagi:2011xp,
    author = "Yagi, Kent and Stein, Leo C. and Yunes, Nicol{\'a}s and Tanaka, Takahiro",
    title = "{Post-Newtonian, Quasi-Circular Binary Inspirals in Quadratic Modified Gravity}",
    eprint = "1110.5950",
    archivePrefix = "arXiv",
    primaryClass = "gr-qc",
    doi = "10.1103/PhysRevD.85.064022",
    journal = "Phys. Rev. D",
    volume = "85",
    pages = "064022",
    year = "2012",
    note = "[Erratum: Phys.Rev.D 93, 029902 (2016)]"
}

@article{Sotiriou:2013qea,
    author = "Sotiriou, Thomas P. and Zhou, Shuang-Yong",
    title = "{Black hole hair in generalized scalar-tensor gravity}",
    eprint = "1312.3622",
    archivePrefix = "arXiv",
    primaryClass = "gr-qc",
    doi = "10.1103/PhysRevLett.112.251102",
    journal = "Phys. Rev. Lett.",
    volume = "112",
    pages = "251102",
    year = "2014"
}

@article{Barausse:2016eii,
    author = "Barausse, Enrico and Yunes, Nicol{\'a}s and Chamberlain, Katie",
    title = "{Theory-Agnostic Constraints on Black-Hole Dipole Radiation with Multiband Gravitational-Wave Astrophysics}",
    eprint = "1603.04075",
    archivePrefix = "arXiv",
    primaryClass = "gr-qc",
    doi = "10.1103/PhysRevLett.116.241104",
    journal = "Phys. Rev. Lett.",
    volume = "116",
    number = "24",
    pages = "241104",
    year = "2016"
}

@article{Cardoso:2019rvt,
    author = "Cardoso, Vitor and Pani, Paolo",
    title = "{Testing the nature of dark compact objects: a status report}",
    eprint = "1904.05363",
    archivePrefix = "arXiv",
    primaryClass = "gr-qc",
    doi = "10.1007/s41114-019-0020-4",
    journal = "Living Rev. Relativ.",
    volume = "22",
    number = "1",
    pages = "4",
    year = "2019"
}

@article{Vaglio:2022flq,
    author = "Vaglio, Massimo and Pacilio, Costantino and Maselli, Andrea and Pani, Paolo",
    title = "{Multipolar structure of rotating boson stars}",
    eprint = "2203.07442",
    archivePrefix = "arXiv",
    primaryClass = "gr-qc",
    doi = "10.1103/PhysRevD.105.124020",
    journal = "Phys. Rev. D",
    volume = "105",
    number = "12",
    pages = "124020",
    year = "2022"
}

@article{Goodman:2010dyf,
    author = "Goodman, Jonathan and Weare, Jonathan",
    title = "{Ensemble samplers with affine invariance}",
    doi = "10.2140/camcos.2010.5.65",
    journal = "Commun. Appl. Math. Comput. Sc.",
    volume = "5",
    number = "1",
    pages = "65--80",
    year = "2010"
}

@article{Foreman-Mackey:2012any,
    author = "Foreman-Mackey, Daniel and Hogg, David W. and Lang, Dustin and Goodman, Jonathan",
    title = "{emcee: The MCMC Hammer}",
    eprint = "1202.3665",
    archivePrefix = "arXiv",
    primaryClass = "astro-ph.IM",
    doi = "10.1086/670067",
    journal = "Publ. Astron. Soc. Pac.",
    volume = "125",
    pages = "306--312",
    year = "2013"
}

\end{document}